\documentclass[twocolumn,nofloatfix]{aastex702}
\journalinfo{}
\ifdefined\pdfminorversion\pdfminorversion=7\fi
\usepackage{amsmath,amssymb,graphicx,booktabs,xcolor,array,xurl,needspace,float,etoolbox}
\hypersetup{hypertexnames=false,pdftitle={A Multibeam Track-Score Filtering Framework for FAST Narrowband Technosignature Searches toward K2-18},pdfauthor={Zhen-Zhao Tao et al.}}
\graphicspath{{./}}
\shorttitle{FAST Track-Score Filtering}
\shortauthors{Tao et al.}
\apptocmd{\thebibliography}{\footnotesize}{}{\errmessage{Bibliography font hook failed}}
\newsavebox{\tableinputbox}
\newsavebox{\tableactualbox}
\newenvironment{actualtabular}[1]{\setbox\tableinputbox=\hbox\bgroup\begin{tabular}[t]{#1}}{\end{tabular}\egroup\setbox0=\hbox{\unhbox\tableinputbox\global\setbox\tableactualbox=\lastbox}\noindent\makebox[\linewidth][c]{\usebox{\tableactualbox}}}
\newenvironment{naturaltabular}[1]{\setbox\tableinputbox=\hbox\bgroup\begin{tabular}[t]{#1}}{\end{tabular}\egroup\setbox0=\hbox{\unhbox\tableinputbox\global\setbox\tableactualbox=\lastbox}\usebox{\tableactualbox}}
\newcommand{\affone}{College of Computer and Information Engineering, Dezhou University, Dezhou 253023, China}
\newcommand{\afftwo}{Institute for Astronomical Science, Dezhou University, Dezhou 253023, China}
\newcommand{\affthree}{School of Physics and Astronomy, Beijing Normal University, Beijing 100875, China}
\newcommand{\afffour}{Institute for Frontiers in Astronomy and Astrophysics, Beijing Normal University, Beijing 102206, China}
\newcommand{\afffive}{School of Physics and Electronic Information, Dezhou University, Dezhou 253023, China}
\begin{document}
\raggedbottom
\title{A Multibeam Track-Score Filtering Framework for FAST Narrowband Technosignature Searches toward K2-18}
\author[0000-0002-4683-5500]{Zhen-Zhao Tao}
\email{}
\affiliation{\affone}
\affiliation{\afftwo}
\author{Yong-Zheng Li}
\email{}
\affiliation{\affone}
\affiliation{\afftwo}
\author[0000-0002-1190-473X]{Jian-Kang Li}
\email{}
\affiliation{\affthree}
\affiliation{\afffour}
\author[0000-0002-8719-3137]{Bo-Lun Huang}
\email{}
\affiliation{\affthree}
\affiliation{\afffour}
\author{Hong-Feng Wang}
\email{}
\affiliation{\affone}
\affiliation{\afftwo}
\author{Kai Hu}
\email{}
\affiliation{\affone}
\affiliation{\afftwo}
\author[0009-0007-0823-9381]{Dan-Dan Zhang}
\email[show]{zdd@dzu.edu.cn}
\affiliation{\afffive}
\affiliation{\afftwo}
\author[0000-0002-3363-9965]{Tong-Jie Zhang}
\email[show]{tjzhang@bnu.edu.cn}
\affiliation{\affthree}
\affiliation{\afffour}
\affiliation{\afftwo}
\correspondingauthor{Dan-Dan Zhang and Tong-Jie Zhang}

\begin{abstract}
Sensitive narrowband technosignature searches with single-dish telescopes produce large candidate populations. We present a multibeam track-score filtering framework for the Five-hundred-meter Aperture Spherical radio Telescope (FAST), applied to three observations of the unresolved K2-18 system. Six simultaneous off-target beams define an empirical intensity reference for the central target beam (M01). Two scores quantify excess emission along a predicted frequency track and its temporal persistence. Density clustering and fixed retention rules then select candidates for inspection. Rules developed on the May epoch were applied unchanged to July, with each epoch's clustering fitted to uninjected science data before injection evaluation. The M01 workflow reduced 761,896 initial hits to 5,257 retained rows (99.31\%, including band-edge trimming). Of 3,000 M01-only synthetic signals in predefined usable subbands, with nominal amplitude parameter $q=100$--150, 2,815 were recovered (93.83\%). Relative to point-only filtering, the hierarchy reduced retained injection-candidate rows from 13,882 to 8,122 at the cost of two additional unrecovered injections. Varying one score parameter at a time, with upstream search and pre-selection fixed, yielded 2,488--2,833 recovered IDs and 692--15,460 retained science rows. Empirical background trajectories characterize score distributions without providing a full-pipeline false-positive rate. Seven-beam inspection found no credible narrowband candidate with approximately linear frequency drift. The validation measures workload reduction and signal preservation for the tested population. It does not establish completeness near the detection threshold.
\end{abstract}
\keywords{Astronomy data analysis (1858) --- Exoplanet systems (484) --- Radio telescopes (1360) --- Search for extraterrestrial intelligence (2127) --- Technosignatures (2128)}

\section{Introduction}\label{sec:1}
Radio searches for extraterrestrial intelligence (SETI) seek emission that could indicate technology beyond Earth (\citealt{cocconi59}; \citealt{tarter01}). Proposed radio technosignatures include narrowband emission, pulses, and other broadband or time-variable signals. Here we consider narrowband signals whose frequencies evolve approximately linearly during an observation. High-resolution drift searches are sensitive to this signal class, but radio-frequency interference (RFI) and instrumental features can also exceed the detection threshold (\citealt{enriquez17}; \citealt{price20}). The resulting candidate populations require filtering methods with explicit selection rules and quantified signal-preservation limits.

FAST combines a large collecting area with simultaneous multibeam observations (\citealt{nan11}; \citealt{jiang20}). Previous FAST searches have used multibeam coincidence matching (MBCM), including blind-search extensions, to identify features inconsistent with localization to the target beam (\citealt{tao22_fast_mbcm}; \citealt{luan23_mbcm_blind}; \citealt{tao23_barnard_fast}; \citealt{luan25_m_dwarfs}). Multibeam point-source scanning and position switching further exploit the relation between source position and beam response (\citealt{huang23_mbps}; \citealt{li26_dual_backend}). These approaches establish simultaneous off-target observations as a useful means of assessing spatial localization.

We extend this use of spatial information by comparing the target and reference beams along each candidate's predicted frequency track. After hit-level multibeam pre-selection, the off-target dynamic spectra define an empirical intensity reference. A vote score measures the frequency-weighted fraction of nearby pixels that exceed this reference, and a continuity score measures the fraction of time samples with an excess near the track. These two scores summarize observable morphology in a compact space suitable for grouping recurring candidate populations.

We group candidates with hierarchical density-based spatial clustering of applications with noise (HDBSCAN; \citealt{campello15}; \citealt{mcinnes17}) and apply explicit retention rules. HDBSCAN has already been used for unsupervised anomaly detection and RFI classification in technosignature searches (\citealt{jacobsonbell25}). \citet{li26_3i_atlas} also applied HDBSCAN to hit filtering in a FAST narrowband search toward 3I/ATLAS, using frequency, drift rate, and logarithmic search S/N as clustering features. Our contribution is to combine two physically motivated FAST multibeam scores with a clustering model fitted to uninjected science data and to measure the additional candidate reduction relative to point-only filtering. The cluster labels describe density structure in score space and carry no intrinsic astrophysical classification.

We demonstrate the method with observations of the K2-18 system. K2-18b is a validated transiting planet around an M dwarf at a distance of 38.03 pc, with a radius of approximately $2.37R_\oplus$ and an orbital period of 32.94 days (\citealt{montet15}; \citealt{nasaexoarchive}). A second radial-velocity candidate, K2-18c, has a proposed orbital period of 8.96 days, although its status remains debated (\citealt{cloutier17}; \citealt{sarkis18}). Atmospheric studies of K2-18b (\citealt{benneke19}; \citealt{madhusudhan23,madhusudhan25}; \citealt{wogan24}; \citealt{luque25}; \citealt{stevenson25}) are independent of the interpretation of this technosignature search. Because FAST cannot spatially resolve the planets from the host star, our observations constrain the unresolved system. A complementary narrowband search with the Karl G. Jansky Very Large Array (VLA) and MeerKAT also found no credible candidate (\citealt{k218b_vla_meerkat26}).

\begingroup
Breakthrough Listen Interesting Signal Search (BLISS; \citealt{west25_bliss}) supplies the primary hit population. A separate turboSETI search (\citealt{enriquez19}) checks the observational conclusion with an independent drift-search implementation. It neither filters the BLISS hit list nor benchmarks the relative speed or efficiency of the two programs. Figure~\ref{fig:1} summarizes the science and injection branches, and Section~\ref{sec:3.7.1} describes the independent check. Section~\ref{sec:2} presents the observations, beam geometry, and initial search. Section~\ref{sec:3} defines the filtering method, injection validation, candidate assessment, and complementary tests. Section~\ref{sec:4} reports the results, and Sections~\ref{sec:5} and \ref{sec:6} discuss their interpretation and limitations.
\endgroup

\section{Observations, Beam Configuration, and Initial Search}\label{sec:2}
\subsection{Observations and Simultaneous Reference Beams}\label{sec:2.1}
We use FAST tracking observations of K2-18 obtained on 2025 May 09, July 10, and July 18 with the L-band 19-beam receiver and SETI backend. The pointing center was the host-star catalogue position, R.A.\ $=11^{\rm h}30^{\rm m}14.43^{\rm s}$, decl.\ $=+07^\circ35'16.19''$ (J2000; \citealt{nasaexoarchive}). The central beam, M01, is the ON-target beam, and M08, M10, M12, M14, M16, and M18 provide simultaneous off-axis references, hereafter OFF beams. ON and OFF thus denote simultaneous beam roles rather than alternating pointings.

\begin{figure*}[!htbp]
\centering
\includegraphics[width=0.65\linewidth]{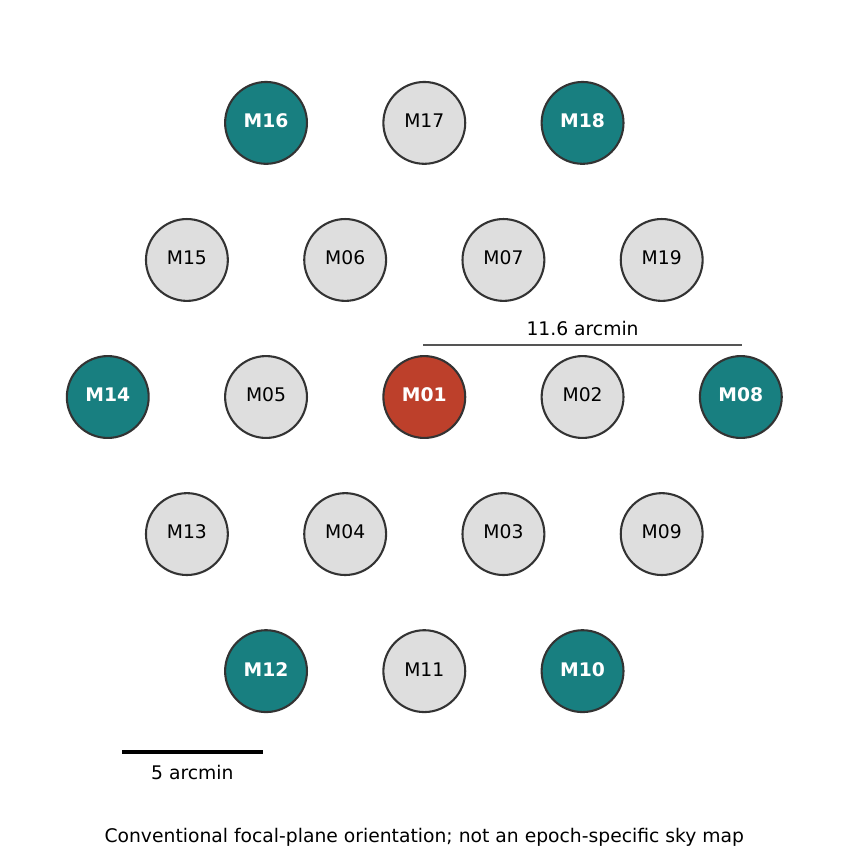}
\caption{Idealized FAST 19-beam focal-plane geometry using published beam numbering and nominal separations (\citealt{jiang20}; \citealt{tao22_fast_mbcm}). M01 (red) is the target beam, and M08, M10, M12, M14, M16, and M18 (teal) are the six OFF references. Gray circles mark beams omitted from the primary seven-beam analysis. The $3.0'$ circle diameters illustrate a representative width rather than measured beam contours. The center-to-reference and nearest-neighbor separations are $11.6'$ and $5.8'$, respectively. The orientation is conventional, and sidelobes are omitted.}\label{fig:2}
\end{figure*}

\begingroup
The six OFF beams lie at the outer vertices of the receiver's hexagonal layout, approximately $11.6'$ from M01 (Figure~\ref{fig:2}; \citealt{jiang20}; \citealt{tao22_fast_mbcm}). Their azimuthal distribution and separation from the central beam make them useful references for target-centered emission. The nominal nearest-neighbor spacing is approximately $5.8'$. Published M01 half-power beam widths range from about $2.8'$ to $3.4'$ across L band, with broader widths for some outer beams. The six selected OFF beams have a mean tabulated width of approximately $3.51'$ at 1060 MHz (\citealt{jiang20}). These instrument-characterization values were not measured during the present observations. A source at the M01 center lies well outside the nominal OFF main lobes, although its OFF response need not vanish. This has two consequences. An OFF detection reaching the search threshold of S/N$\geq10$ and satisfying the frequency and drift coincidence conditions can trigger rejection during pre-selection. Weaker OFF emission can still raise the empirical reference envelope and reduce the M01 track scores.
\endgroup

\begingroup
To test signal preservation for a specified population, we add synthetic signals to separate copies of each epoch's observed M01 intensities, retain the six original OFF-beam products, and search and filter the modified M01 data. The original, uninjected science data for each epoch determine the score scaling, clustering, and cluster-retention decisions. We then freeze these quantities and evaluate recovery in the corresponding injection branch. Figure~\ref{fig:1} summarizes both branches, with signal generation and matching described in Section~\ref{sec:3.6}.
\endgroup

\begingroup

\begin{figure*}[!htbp]
\centering
\includegraphics[width=\linewidth]{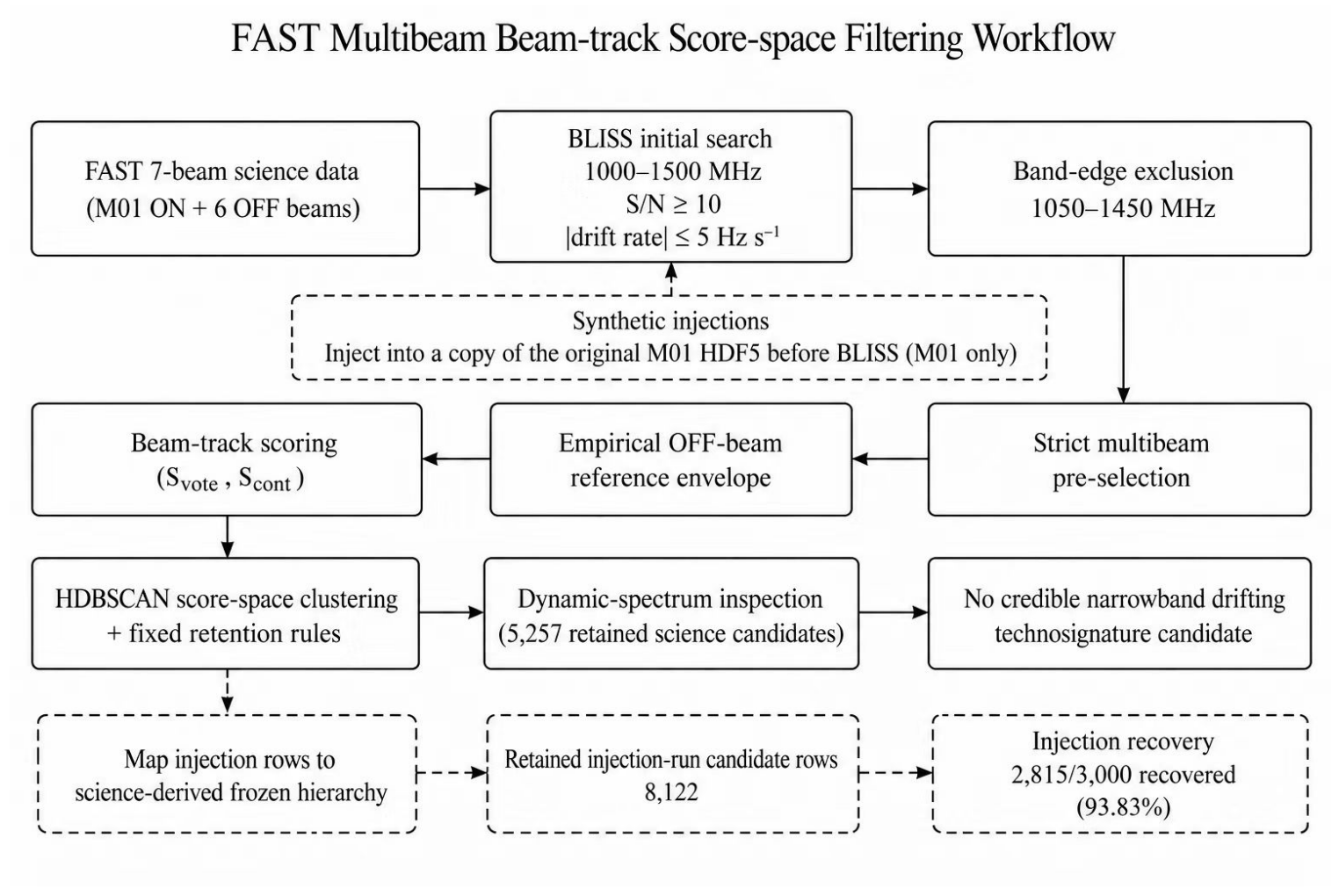}
\caption{Science workflow and injection validation. Solid boxes trace the uninjected science analysis, and dashed boxes trace the injection branch. The intensity products use Hierarchical Data Format version 5 (HDF5). Synthetic signals are added to a copy of the original M01 intensity product before a new BLISS search, while the six OFF products and their hit catalogues remain unchanged. Both branches undergo band restriction, multibeam pre-selection, and scoring. Only uninjected science candidates determine each epoch's score scaling, HDBSCAN hierarchy, and cluster-retention decisions. These quantities are then frozen, and injection-run candidates are assigned by approximate prediction without refitting or changing thresholds. Retained candidate rows and recovered injection IDs are different counting units. Recovery is conditional on the tested M01-only population with $q=100$--150 and does not measure general search completeness. The point-only ablation and independent turboSETI search are omitted from the diagram.}\label{fig:1}
\end{figure*}
\endgroup

\begingroup
The FAST SETI backend produces high-frequency-resolution dynamic spectra in Flexible Image Transport System (FITS) format. We use Hierarchical Data Format version 5 (HDF5) products converted from these FITS data, with files available for all 19 beams, M01--M19, in each epoch. The primary BLISS analysis uses seven beams per epoch. The independent turboSETI search includes raw hits from all 19 beams, whereas its event finder uses the seven ON/OFF analysis beams (Section~\ref{sec:3.7.1}). The archived products establish this file inventory. Acquisition and calibration logs have not been independently verified.
\endgroup

Multibeam coincidence tests compatibility with target-centered localization under this geometry. A sufficiently bright celestial source can nevertheless produce detectable OFF response through sidelobes or other beam response, and a noncentral source may depart from the assumed M01-only pattern. Rejecting matched OFF counterparts can therefore remove celestial signals, including exceptionally bright sources centered on M01. Because an epoch-specific, frequency-dependent sidelobe model is unavailable, we restrict the injection interpretation accordingly (Section~\ref{sec:3.6.1}) and inspect the multibeam context before assessing retained candidates.

The HDF5 dynamic spectra contain total intensity formed by summing the two linear-polarization powers, XX+YY. We use these raw backend intensities for primary scoring, with no additional time or frequency smoothing during vetting. The sampling interval is $t_{\rm samp}=10.20054733$ s, and the channel width is approximately 7.45 Hz. Table~\ref{table:1} lists the time dimensions. Accumulated integration is $N_t t_{\rm samp}$, while the track spans $T_{\rm span}=(N_t-1)t_{\rm samp}$ between the first and last sample centers. The three observing epochs provide sparse coverage of possible transmitter activity and orbital phase.

\begin{table*}[!htbp]\centering\caption{FAST Observation Log for K2-18}\label{table:1}\small
\begin{actualtabular}{lrrrrr}\toprule Epoch & UTC range & $t_{\rm samp}$ (s)&$N_t$&$N_tt_{\rm samp}$ (s)&$(N_t-1)t_{\rm samp}$ (s)\\\midrule
2025-05-09&11:10--11:30&10.20054733&116&1183.26&1173.06\\
2025-07-10&10:06--10:16&10.20054733&58&591.63&581.43\\
2025-07-18&08:56--09:06&10.20054733&58&591.63&581.43\\\bottomrule\end{actualtabular}
\tablecomments{Dates and times are UTC. The initial search covers 1000--1500 MHz, and science vetting covers 1050--1450 MHz. Accumulated integration enters the nominal radiometer sensitivity, whereas the elapsed first-to-last sample-center span defines the sampled track. The products contain backend XX+YY total intensity, with no additional global robust per-beam normalization in the primary analysis.}\end{table*}

\begingroup
\subsection{Initial Narrowband Search}\label{sec:2.2}
We search the seven uninjected beam products with BLISS v0.0.1rc8, obtaining separate narrowband hit tables for each beam. The search covers 1000--1500 MHz with a signal-to-noise ratio (S/N) threshold of 10 and trial linear drift rates $|\dot\nu|\leq5$ Hz s$^{-1}$. Noise power is estimated with the masked standard-deviation estimator, and drift integration includes desmearing (Table~\ref{table:2}). The archived search wrapper and software requirements support these settings, but do not specify every historical option. In particular, the wrapper does not state a zero-drift policy, which cannot be inferred from the defaults of a newer release. The later candidate assessment independently allows zero- and near-zero-drift signals. The saved science M01 catalogues in 1050--1450 MHz contain 40,192, 193,733, and 53,125 rows reporting exactly zero drift in the three epochs. After pre-selection, the respective counts are 768, 1,048, and 1,554, with 78, 46, and 6 ultimately retained. These outputs contain zero-drift rows. Stage-wise recovery of exact-zero-drift injections is reported in Section~\ref{sec:4.2}.
\endgroup

\begingroup
The adopted July 18 M14 catalogue was constructed by searching 32 frequency slices separately and merging their outputs. The slice cores are disjoint. At each internal seam, however, each of the two adjacent slices extends 1,024 channels into the other's core, giving an overlap of 2,048 channels. The 32 slices report 54,685 rows in total. During merging, each slice contributes only candidates whose start frequencies lie within its own core. This rule excludes 42 rows and leaves 54,643. The totals from the individual slice logs and candidate tables agree, and repeating the merge with this rule reproduces the adopted catalogue.

The 32 cores partition the original 67,108,864-channel range into half-open intervals of 2,097,152 channels. Core membership uses the reported start frequency, converted to the original channel coordinate and rounded with NumPy \texttt{rint}. At the $5$ Hz s$^{-1}$ search limit, the inspected implementation requires a conservative 404-channel allowance for drift, desmearing, and the immediate grouping neighborhood, within the 1,024-channel external padding. All 37,665 adopted M14 rows in the vetted band pass the outer-slice margin check. BLISS estimates the masked mean and standard deviation over time and frequency within each internal coarse block. Interior slices use 262,400-channel blocks (262,272 in the end slices), compared with 262,144 in the full-band configuration. Slicing therefore changes noise-estimation domains and internal boundaries. These checks establish margins for reported tracks and local operations, but do not establish search completeness or identical S/N and threshold behavior.

\begin{table}[!t]\centering\caption{Initial Search and Subsequent Comparison Settings}\label{table:2}
\begin{tabular}{@{}p{.30\linewidth}p{\dimexpr.70\linewidth-2\tabcolsep\relax}@{}}\toprule Item & Adopted setting and scope\\\midrule
Primary search & BLISS v0.0.1rc8, M01, M08, M10, M12, M14, M16, M18\\
Data and sampling & XX+YY, $t_{\rm samp}=10.20054733$ s, $\delta\nu\simeq7.45058$ Hz\\
Frequency and drift coverage & 1000--1500 MHz, $-5\leq\dot\nu\leq5$ Hz s$^{-1}$\\
Detection and integration & S/N$\geq10$, masked standard deviation, desmearing enabled\\
Science-vetting band & M01 start frequencies in 1050--1450 MHz\\
Multibeam match & Three channels ($\simeq22.35$ Hz) and one epoch-specific drift step\\
Injection proposals & Zero-drift branch plus nonzero proposals within $\pm4$ Hz s$^{-1}$\\
Injection-recovery match & 22.5 Hz and three epoch-specific drift steps\\
Drift-grid steps & 0.00635139 Hz s$^{-1}$ (May), 0.01281421 Hz s$^{-1}$ (July)\\\bottomrule\end{tabular}
\tablecomments{The first four rows define the primary search. The remaining rows specify subsequent filtering, injection, and matching operations. Integration times are given in Table~\ref{table:1}, and this section also describes the July 18 M14 slice-and-merge treatment. A complete historical execution manifest, including implicit software defaults, is unavailable.}\end{table}

We compared the adopted sliced catalogue with a saved historical catalogue containing 54,179 rows. Matching start frequencies rounded to 1 Hz and drift rates rounded to five decimal places in Hz s$^{-1}$ pairs 53,919 rows between the catalogues. There are 260 rows unique to the historical catalogue and 724 unique to the sliced catalogue, with many of the latter concentrated near 1075 MHz. We then repeated multibeam pre-selection under the same conditions, changing only the M14 catalogue. Either catalogue yields 29,572 M01 candidates in the science branch and 30,536 in the injection branch. Within each branch, the retained candidates and their order are identical row by row.
\endgroup

Line-of-sight acceleration produces an apparent frequency drift $\dot\nu\simeq(a_\parallel/c)\nu$. A finite drift interval therefore covers a frequency-dependent range of projected accelerations, and curvature during an observation can invalidate the linear-track approximation. Finite time averaging also broadens a drifting signal. At 5 Hz s$^{-1}$, the frequency changes by approximately 51 Hz during one 10.20054733-s sample, spanning about 6.8 nominal channels. Desmearing does not recover information lost through recorded averaging or guarantee uniform detection efficiency across drift rates. The drift interval and time--frequency resolution are thus integral to the sensitivity specification (\citealt{margot21}).

\begingroup
We use \emph{hit} for a threshold-crossing search trigger and \emph{candidate} for a hit retained for further analysis. Candidate rows need not correspond one-to-one to physical emitters. A \emph{credible candidate} remains compatible with the targeted signal class after automated filtering and seven-beam inspection. This designation would not establish an extraterrestrial origin. The primary BLISS workflow carries M01 rows and simultaneous OFF references into the filtering stages below, without constructing alternating-ON/OFF cadence events.
\endgroup

\begingroup
\section{Methods}\label{sec:3}
\subsection{Multibeam Pre-selection}\label{sec:3.1}
We first restrict the M01 BLISS hits to start frequencies between 1050 and 1450 MHz, excluding 50 MHz at each band edge. Each remaining hit is compared with the six simultaneous OFF catalogues and excluded if any OFF hit satisfies both
\begin{equation}|\nu_{\rm M01}-\nu_{\rm OFF}|\leq3\delta\nu.\label{eq:1}\end{equation}
\begin{equation}|\dot\nu_{\rm M01}-\dot\nu_{\rm OFF}|\leq\Delta\dot\nu_e.\label{eq:2}\end{equation}
where $\delta\nu\simeq7.45058$ Hz and $\Delta\dot\nu_e$ is one drift-grid step for epoch $e$. The implementation allows a relative numerical margin of $10^{-6}$ in the drift comparison. The steps are approximately 0.00635139 Hz s$^{-1}$ in May and 0.01281421 Hz s$^{-1}$ in July, consistent with $\delta\nu/T_{\rm span}$ and the discrete candidate-table coordinates. Under the geometric assumptions in Section~\ref{sec:2.1}, coincidence flags features unlikely to be localized to M01. Surviving rows proceed to intensity-based scoring without an astrophysical classification. Injection-frequency exclusions do not affect this science selection. Multibeam pre-selection directly compares the start frequencies in the candidate tables of different beams within the same epoch (the \texttt{start\_freq\_MHz} column). Postprocessing sets the first sample of the common time grid to $t=0$ and takes the tabulated start frequency as the frequency at that time. The injection catalogues use the same time origin.
\endgroup

\subsection{Empirical OFF-beam Reference Envelope}\label{sec:3.2}
For each surviving M01 track, we read the six OFF intensity arrays on the same time--frequency grid and combine them into a pixel-wise reference. Denoting the intensity in OFF beam $b$ by $I_b(t_i,\nu_j)$ and taking $N_{\rm off}=6$, we define
\begin{equation}\mu_{\rm off}(t_i,\nu_j)=\frac{1}{N_{\rm off}}\sum_{b=1}^{N_{\rm off}}I_b(t_i,\nu_j).\label{eq:3}\end{equation}
\begin{equation}\sigma^2_{\rm off}(t_i,\nu_j)=\frac{1}{N_{\rm off}}\sum_{b=1}^{N_{\rm off}}[I_b(t_i,\nu_j)-\mu_{\rm off}]^2.\label{eq:4}\end{equation}
\begin{equation}I^{\rm env}_{\rm off}(t_i,\nu_j)=\mu_{\rm off}(t_i,\nu_j)+k\sigma_{\rm off}(t_i,\nu_j),\quad k=2.\label{eq:5}\end{equation}
The implementation ignores NaNs when calculating the mean and population standard deviation. Equations~\eqref{eq:3}--\eqref{eq:5} give the all-finite case. The M01 excess map is
\begin{equation}B(t_i,\nu_j)=\mathbf{1}[I_{\rm M01}(t_i,\nu_j)>I^{\rm env}_{\rm off}(t_i,\nu_j)].\label{eq:6}\end{equation}
The spread term raises the reference level where the OFF beams disagree, requiring a larger M01 excess than a mean-only comparison. We adopt the multiplier $k$ empirically. The six beams have unequal responses and can contain correlated RFI, so their intensities cannot be treated as independent Gaussian samples. Accordingly, the mean-plus-$2\sigma$ envelope is not a calibrated 95\% upper confidence bound, and $B$ indicates intensity excess rather than statistical significance.

The OFF-envelope products for all three epochs record $k=2$, \texttt{ddof=0}, and \texttt{floor\_off\_max=0}. These attributes verify that the adopted products use the six-beam mean plus twice the population standard deviation, with no maximum-OFF floor, regardless of optional code branches.

Equations~\eqref{eq:3}--\eqref{eq:6} use the original backend XX+YY intensities without per-beam flux calibration or global robust normalization. Beam-dependent gain, bandpass, and polarization response can therefore affect the comparison (\citealt{jiang20}; \citealt{chen25_fast_stokes}; \citealt{ching25_fast_polarization}; \citealt{li26_3i_atlas}). We examine a global normalization in Section~\ref{sec:3.8.2}. That test and the median/interquartile scaling of the two scores below address different transformations. Neither establishes equal beam gains.

\subsection{Beam-track Vote and Continuity Scores}\label{sec:3.3}
The vote score measures the frequency-weighted extent of excess emission near a trial track, and the continuity score measures its occurrence across time samples. For candidate $r$, the tabulated endpoints define the sampled line
\begin{equation}\begin{gathered}\nu_r(t_i)=\nu_{{\rm start},r}+\frac{i}{N_t-1}(\nu_{{\rm end},r}-\nu_{{\rm start},r}),\\i=0,\ldots,N_t-1.\end{gathered}\label{eq:7}\end{equation}
The postprocessing code derives the end frequency from the tabulated start frequency, drift rate, and first-to-last sample-center span, rather than the accumulated integration. Defining $d_{r,ij}=|\nu_j-\nu_r(t_i)|$, we assign vote weights
\begin{equation}w_{r,ij}=\exp\left(-\frac{d_{r,ij}^2}{2\sigma_{\rm vote}^2}\right)\mathbf{1}[d_{r,ij}\leq3\sigma_{\rm vote}].\label{eq:8}\end{equation}
\begin{equation}S_{{\rm vote},r}=\frac{\sum_{i,j}w_{r,ij}B(t_i,\nu_j)}{\sum_{i,j}w_{r,ij}}.\label{eq:9}\end{equation}
We adopt a Gaussian standard deviation of 15 Hz, approximately two nominal channels, and truncate the weights at 45 Hz on either side of the track. The weighting favors nearby excess emission while tolerating small frequency-coordinate discrepancies. This scale is an empirical choice whose sensitivity is tested below.
\begin{equation}S_{{\rm cont},r}=\frac{1}{N_t}\sum_i\mathbf{1}[\exists j:d_{r,ij}\leq h_{\rm cont}\land B(t_i,\nu_j)=1].\label{eq:10}\end{equation}
where the corridor half-width $h_{\rm cont}=15$ Hz is independent of $\sigma_{\rm vote}$. Each time sample contributes at most once, regardless of how many nearby channels exceed the envelope. Both scores lie between zero and one for valid tracks, but neither gives the probability of a celestial origin. Intermittent localized emission can have low continuity, while structured interference can score highly. Each candidate retains its two scores and original search coordinates.

\subsection{Density Clustering in the Two-score Space}\label{sec:3.4}
HDBSCAN identifies neighboring points that remain dense relative to their surroundings across a hierarchy of density levels (\citealt{campello15}; \citealt{mcinnes17}). It can leave sparse points unassigned, with label $-1$ (``noise''), rather than forcing every candidate into a fixed number of groups. This allows recurrent morphologies to form dense groups while isolated candidates remain available for assessment. We use this density structure in the explicit retention rules below.

The clustering features are $S_{\rm vote}$ and $S_{\rm cont}$. Search S/N, frequency, and drift rate are excluded. Within each epoch, we calculate the score medians and interquartile ranges (IQRs) from the uninjected science population and transform feature $s$ as
\begin{equation}z_s=\frac{s-\operatorname{median}_{\rm science}(s)}{\operatorname{IQR}_{\rm science}(s)}.\label{eq:11}\end{equation}
The implementation replaces a nonpositive or nonfinite IQR with one. We fit the scaled science points with HDBSCAN v0.8.40, using Euclidean distance, \texttt{min\_cluster\_size=50}, \texttt{min\_samples=20}, and excess-of-mass cluster selection. The minimum cluster size sets the smallest group retained in the condensed hierarchy, while \texttt{min\_samples} controls the local-density estimate and membership conservativeness. Excess-of-mass selection favors clusters that persist through the hierarchy. A cluster groups similar scores without identifying a transmitter, RFI mechanism, or source class. Likewise, the noise label denotes absence of cluster membership, not verified thermal or instrumental noise.

\subsection{Label-dependent Candidate-retention Rules}\label{sec:3.5}
We evaluate cluster retention from medians in the original, unscaled score coordinates. A non-noise cluster is retained when
\begin{equation}\widetilde S_{\rm cont}\geq0.75\quad\text{or}\quad(\widetilde S_{\rm cont}\geq0.60\land\widetilde S_{\rm vote}\geq0.10).\label{eq:12}\end{equation}
We retain every member of a selected cluster and exclude all members of other non-noise clusters. A noise-labeled point is retained when either of the following conditions is satisfied,
\begin{equation}S_{\rm cont}\geq0.35,\label{eq:13}\end{equation}
\begin{equation}S_{\rm cont}\geq0.20\quad\text{and}\quad S_{\rm vote}\geq0.05.\label{eq:14}\end{equation}
The density label selects between the cluster and point rules. The stricter cluster-median criterion suppresses dense populations with weak collective track evidence, while the more permissive point criterion allows isolated candidates to survive. These empirical rules balance candidate workload against signal preservation without assigning calibrated class probabilities. We test their combined effect against applying the point rule to every candidate (Section~\ref{sec:3.8.1}).

We fixed the score definitions, hyperparameters, and retention thresholds during development on the May epoch and applied them unchanged to July. The records establish these adopted choices and a later May-only local sensitivity test, but not an exhaustive optimization. Throughout the injection validation, ``frozen'' refers to the fitted model within an epoch. Each epoch's uninjected science data determine its score scaling and clustering, which are then held fixed for its injected data. The July evaluations therefore share the May-developed rules while using their own science-derived density structures.

\begingroup
\subsection{Synthetic-signal Validation}\label{sec:3.6}
\subsubsection{Synthetic-signal Generation and Placement}\label{sec:3.6.1}
We test whether the search and filtering preserve a specified population of target-centered signals in the observed backgrounds. For each epoch, 1,000 synthetic signals are added to a copy of the M01 XX+YY HDF5 intensity product, leaving the six OFF products unchanged. We rerun BLISS on injected M01 data with the adopted settings, then apply the same band restriction and multibeam pre-selection against the original OFF science catalogues. Scores are recalculated from the modified M01 intensities and unchanged OFF envelope. Injections thus enter before searching, rather than as artificial hit-table rows, and remain separate from the uninjected science counts.
\endgroup

The M01-only model represents target-centered emission without detectable leakage into the reference beams. The OFF-beam separations motivate this approximation, but sidelobes or other beam response can make a sufficiently bright M01-centered source detectable in OFF beams. Because the injections omit frequency-dependent multibeam and sidelobe responses, the measured recovery fraction is conditional on this restricted signal population.

\begingroup
We use setigen (\citealt{brzycki22}) to generate constant-amplitude Gaussian frequency profiles on linear tracks, evaluated at the existing time--frequency samples. The proposed full widths at half maximum are 7.45, 14.90, and 22.35 Hz, with equal probabilities. A nominal amplitude parameter $q$ is drawn uniformly between 100 and 150. This parameter is distinct from the S/N measured by BLISS. The recovered generation script and inspected setigen 2.7.0 implementation convert $q$ to amplitude through
\begin{equation}A=\frac{q\widehat\sigma}{\sqrt{N_t}}.\label{eq:15}\end{equation}
where $A$ is the continuous Gaussian peak coefficient, $N_t$ is the number of time samples in the input window, and $\widehat\sigma$ estimates the local intensity-background scale. By default, the scale is the population standard deviation across all time samples of the approximately 30-kHz input window, after symmetric $3\sigma$ clipping about the median for at most five iterations. If the library conversion raises an exception, the script uses 1.4826 times the median absolute deviation (MAD), falling back to the ordinary standard deviation if this scale is nonfinite or nonpositive. Equation~\eqref{eq:15} includes no width or drift correction. When the profile center falls between channel samples, the largest sampled increment can be smaller than $A$.
\endgroup

The injection catalogues preserve $q$, frequency, drift, width, seed, and placement information, but not each realized amplitude $A$, background estimate, or fallback branch. The recovered code specifies the profile and amplitude-conversion procedure, whereas the inspected library installation does not establish the historical runtime. Neither the exact generator invocation nor the historical setigen version has been verified from a preserved execution record. We therefore report $q$ as a generator parameter without assigning an unverified measured-S/N range.

Frequency proposals are uniform within each usable interval and rounded to a nominal 7.45-Hz planning grid referenced to its lower edge, rather than to exact HDF5 channel centers. A separate branch proposes zero drift with probability 0.10. Nonzero proposals are drawn uniformly over $[-4,4]$ Hz s$^{-1}$ and quantized to 0.05 Hz s$^{-1}$. Values rounded to zero in this branch are assigned $-0.05$ or $+0.05$ Hz s$^{-1}$ with equal probability. The nonzero injection interval is narrower than the $\pm5$ Hz s$^{-1}$ search interval. All tracks span the 116 May samples or 58 July samples. The model omits numerical intra-integration Doppler smearing and subchannel integration.

We accept a proposal only if the full track and its safety margins fit within a 30-kHz window in the selected interval, with at least 10 kHz between neighboring window edges. This prevents overlap between injected windows, although native RFI or astrophysical structure may remain within them. The placement constraints can alter the proposed frequency, drift, width, and amplitude distributions, so the accepted catalogue need not remain uniform. Within each epoch, we concatenate the subband catalogues and renumber the identifiers without further randomization.

\begin{figure*}[!htbp]
\centering
\includegraphics[width=\linewidth]{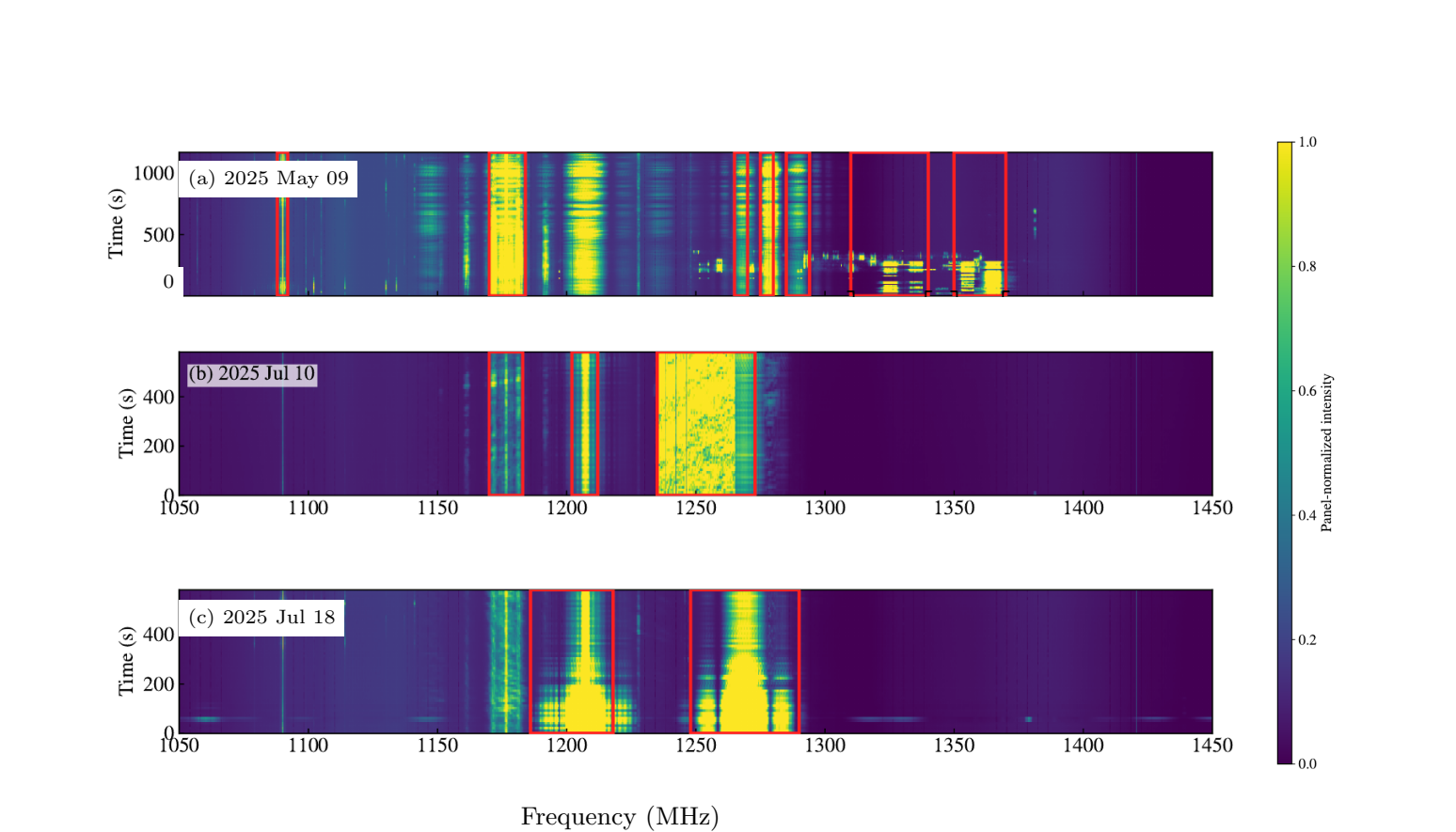}
\caption{M01 dynamic spectra for (a) 2025 May 09, (b) July 10, and (c) July 18. Red boxes mark regions excluded from injection placement, which are included in science vetting. Colors are normalized independently within each panel and do not represent calibrated beam gains.}\label{fig:3}
\end{figure*}

\textit{Usable injection subbands.} We define epoch-specific injection exclusions from full-band dynamic spectra and occupancy diagnostics to avoid strongly contaminated regions. Table~\ref{table:3} lists the usable intervals, counts, and seeds, and Figure~\ref{fig:3} shows the RFI context. These exclusions apply only to injection placement. Science candidates are vetted throughout 1050--1450 MHz.

The relatively large nominal amplitudes probe signal preservation during candidate vetting, rather than the onset of detectability. Strong-injection experiments in earlier unsupervised technosignature work (\citealt{jacobsonbell25}) motivate this emphasis, but do not calibrate our $q$ parameter or imply equivalent S/N and selection functions. Our test does not measure completeness near the S/N$=10$ search threshold or recovery with realistic OFF-beam leakage.

\begin{table*}[!htbp]\centering\caption{Injection Placement by Epoch and Usable Subband}\label{table:3}\begin{actualtabular}{llrr}\toprule Epoch&Usable interval (MHz)&Injected&Seed\\\midrule
2025-05-09&1050--1088&121&12345\\ &1092--1170&249&12346\\ &1184--1265&259&12347\\ &1270--1275&16&12348\\ &1280--1285&16&12349\\ &1294--1310&51&12350\\ &1340--1350&32&12351\\ &1370--1450&256&12352\\
2025-07-10&1050--1170&354&12345\\ &1183--1202&56&12346\\ &1212--1235&68&12347\\ &1273--1450&522&12348\\
2025-07-18&1050--1186&417&12345\\ &1218--1248&92&12346\\ &1290--1450&491&12347\\\bottomrule\end{actualtabular}
\tablecomments{Each epoch contains 1,000 injections. The excluded widths within 1050--1450 MHz are 87, 61, and 74 MHz, respectively. Reproducing the signals requires the generator, backgrounds, catalogue order, and software environment in addition to the seeds.}\end{table*}

\begingroup
\subsubsection{Science-derived Frozen-model Evaluation}\label{sec:3.6.2}
For each epoch, only uninjected science candidates determine the score medians and IQRs, HDBSCAN hierarchy, cluster-median scores, and cluster-retention decisions. We freeze these quantities before transforming the injection-run scores and assigning them with HDBSCAN approximate prediction. Assigned cluster members inherit the existing cluster decision, while label-$-1$ points follow Equations~\eqref{eq:13} and (14). Injection-run rows do not contribute to model fitting, cluster medians, or threshold selection. HDBSCAN approximate prediction returns labels and membership strengths. Membership strength describes a candidate's association with its assigned cluster in score space and is saved only for diagnostics, with no role in filtering.
\endgroup

May serves as the development epoch, and the two July epochs evaluate unchanged score definitions, clustering hyperparameters, and retention rules. Each July evaluation uses its own uninjected science scaling and density structure. This separates rule development from subsequent evaluation while excluding injections from each epoch's fit. The later May parameter test and the revision-stage score-construction tests in Section~\ref{sec:3.8} are retrospective sensitivity analyses, not additional blind validations.

\begingroup
\subsubsection{Recovery Matching and Accounting}\label{sec:3.6.3}
We count recovery by unique injection identifier. A sequential greedy matcher visits injections in catalogue order and considers unused candidate rows, requiring
\begin{equation}|\nu_{\rm cand}-\nu_{\rm inj}|\leq22.5\ {\rm Hz},\label{eq:16}\end{equation}
\begin{equation}|\dot\nu_{\rm cand}-\dot\nu_{\rm inj}|\leq\epsilon_{\dot\nu,e}.\label{eq:17}\end{equation}
where $\epsilon_{\dot\nu,e}=0.01905417$ Hz s$^{-1}$ in May and 0.03844263 Hz s$^{-1}$ in July, corresponding to three drift-grid steps. Recovery matching therefore uses different tolerances from the three-channel ($\simeq22.35$ Hz), one-drift-step multibeam pre-selection. Among compatible unused rows, the matcher minimizes
\begin{equation}D_{ij}=\frac{|\nu_i-\nu_j|}{1\ {\rm Hz}}+100\frac{|\dot\nu_i-\dot\nu_j|}{1\ {\rm Hz\ s^{-1}}}.\label{eq:18}\end{equation}
The quantity $D_{ij}$ ranks eligible matches and has no physical-distance interpretation. Equal rankings are resolved by taking the first candidate in the current CSV reading order. Rows are not sorted again by frequency, S/N, or score before matching. Each injection and candidate can contribute to at most one match, so recovery means assignment of a compatible retained representative rather than accurate parameter estimation. The matching window is much narrower than the separation between injection windows, limiting expected competition between injected signals. Nevertheless, catalogue order and matching conventions affect reproducibility.
\endgroup

\begingroup
We run the same matcher independently from the beginning on four injection-branch tables, comprising the initial validation-band M01 hit catalogue and the candidate catalogues after pre-selection, scoring, and final retention. The 22.5-Hz tolerance compares only the start frequencies at the first time sample. The permitted drift-rate difference allows the two tracks to diverge by a further approximately 22.35 Hz by the end of the observation.

At every checked stage in all three epochs, each injection has at most one candidate satisfying the matching conditions, and no two injections compete for the same candidate. For these data, changing the matching order leaves the selected counterparts, recovered injection IDs, and total recovery counts unchanged.

To check whether hits already present before injection could also satisfy the matching conditions, we compare each injection catalogue with the M01 BLISS hit catalogue from the same epoch's uninjected data, using the same tolerances. These comparison catalogues are restricted to 1050--1450 MHz and precede multibeam pre-selection. Of the 3,000 injections, only two, both from July 18, have compatible hits in the uninjected catalogues. The initial counterparts associated with these two injected IDs, 22 and 103 on July 18, are removed by multibeam pre-selection; neither ID contributes to final recovery. Agreement in start frequency and drift rate alone cannot establish that a candidate was produced by injection, and this coordinate check does not exclude weaker or displaced native structure. Section~\ref{sec:4.2} presents grouped statistics and nearby-candidate checks for initially unmatched injections.

We apply point-only filtering and hierarchy filtering separately to the same scored candidate population and compare the injection IDs recovered by each. The tabulated Wilson intervals are calculated from the recovered and injected counts to describe the observed recovery proportions. Injections within an epoch share the observed background, so their recovery outcomes can be correlated. The interval calculation does not account for this correlation.
\endgroup

\begingroup
\subsection{Independent Search and Candidate Assessment}\label{sec:3.7}
\subsubsection{Independent turboSETI Consistency Check}\label{sec:3.7.1}
We independently search the same 1000--1500 MHz band at the same time--frequency resolution with turboSETI v2.3.2 (\citealt{enriquez19}), using S/N$\geq10$ and a maximum absolute drift of 5 Hz s$^{-1}$. The recorded configuration sets \texttt{min\_drift}$=10^{-5}$ and \texttt{blank\_dc=True}, with graphics processing unit (GPU) acceleration and single-precision arithmetic. No additional \texttt{check\_zero\_drift} argument is recorded. These settings describe the independent search and cannot resolve unspecified BLISS defaults.
\endgroup

\begingroup
turboSETI performs the initial search on all 19 beams, over which the raw-hit totals are summed. Subsequent event filtering uses seven of these beams, read in the order M01, M08, M10, M12, M14, M16, and M18. M01 is the only target (ON) beam, and the other six are simultaneous reference (OFF) beams. This configuration does not require repetition across multiple ON observations. We use \texttt{find\_event\_pipeline}, setting \texttt{filter\_threshold=2}, \texttt{number\_in\_cadence=7}, and \texttt{on\_source\_complex\_cadence}\allowbreak\texttt{='K2-18b\_M01'}.

Event filtering starts with M01 hits having nonzero drift. For each hit, a frequency window is centered on its tabulated frequency. The half-width is the maximum search drift rate recorded in the DAT header multiplied by the accumulated observation duration, giving 5,916.32 Hz in May and 2,958.16 Hz in each July epoch. The M01 hit is rejected if any OFF hit has a frequency strictly inside this window. This step compares frequencies alone, whereas the primary BLISS workflow compares both frequency and drift rate.

Applying these rules to the saved DAT files yields 118, 169, and 112 events in the three epochs. The identifiers, frequencies, drift rates, S/N values, and row order agree with the saved event tables. These events form the input to subsequent candidate assessment. Both searches found no credible candidate, but the raw-hit totals and common nondetection outcome do not establish their relative detection efficiencies. The independent search was not used to tune the primary scores or retention rules.
\endgroup

\subsubsection{Dynamic-spectrum Inspection}\label{sec:3.7.2}
One author assessed the retained uninjected science candidates in M01 and the same six OFF beams. To organize this assessment, the saved accounting associates candidate rows with legacy 3-kHz review windows through proximity to legacy candidate start frequencies. Unassociated rows enter an additional review queue. This procedure neither verifies containment of the full track within a legacy window nor records a manual decision. Completion of the assessment is separately confirmed by the author. A reason-coded decision archive for every candidate is unavailable.

The inspection evaluates narrowband morphology, temporal persistence, approximate linearity, beam-occurrence patterns, and surrounding spectral structure. A credible target-centered candidate must remain compatible with localization to M01 under the adopted model. Zero or near-zero drift alone does not warrant rejection. Shared or comb-like structure can support an RFI or instrumental interpretation when considered in context, but multibeam occurrence alone does not establish terrestrial origin (\citealt{sheikh21_blc1}). The completed assessment includes the additional review queue. It provides neither an exhaustive reason-code catalogue nor a second-reviewer assessment or inter-reviewer agreement measurement.

For display, each beam in the example panels is independently centered on its median and divided by 1.4826 MAD, with a standard-deviation fallback, over a plotted range of $[-1,6]$. This display scaling is separate from primary scoring and does not yield calibrated beam-gain or flux ratios. Section~\ref{sec:4.7} presents two assessed examples, selected for illustration rather than as a probabilistically representative sample.

\subsection{Complementary Validation and Sensitivity Tests}\label{sec:3.8}
\subsubsection{Hierarchy and Fixed-score Ablations}\label{sec:3.8.1}
To measure the contribution of the hierarchy, we hold the scored candidate population, score definitions, point rule, and recovery matcher fixed. The point-only alternative applies Equations~\eqref{eq:13} and (14) to every row, whereas the adopted hierarchy applies the label-dependent rules in Section~\ref{sec:3.5}. This comparison tests clustering together with its cluster-retention rule. It does not isolate density estimation from that rule. We report science and injection-run candidate-row counts separately and measure injection preservation by matched IDs.

We also vary the multibeam and recovery drift tolerances. A separate May-only test varies HDBSCAN hyperparameters and retention thresholds one at a time using fixed score tables. At each setting, the model is fitted to uninjected May science scores and frozen before predicting injection-run scores. This tests local sensitivity of post-scoring decisions while leaving score construction unchanged. July outcomes are not used to retune the adopted settings.

\begingroup
\subsubsection{Global Robust Per-beam Normalization}\label{sec:3.8.2}
A separate ablation compares raw backend intensity with a global robust per-beam normalization while holding the preselected candidate populations fixed,
\begin{equation}I'_b=\frac{I_b-\operatorname{median}(I_b)}{1.4826\operatorname{MAD}(I_b)}.\label{eq:19}\end{equation}
We recompute the OFF envelope and track scores for the transformed intensities, then fit the resulting score spaces independently with unchanged HDBSCAN settings and retention thresholds. This test reruns neither BLISS nor multibeam pre-selection. The intensity transformation is distinct from science-score median/IQR scaling and plot-only scaling, and it does not provide frequency-dependent gain or flux calibration.
\endgroup

\begingroup
Normalization statistics are derived exclusively from the seven uninjected science-beam intensity products in each epoch, over the full 1050--1450 MHz range, including RFI-contaminated frequencies. Each beam uses the same deterministic, regularly spaced channel sample, with all time samples included at the selected channels. In May, every 6,229th channel is sampled, yielding 8,619 channels and 999,804 pixels. In each July epoch, every 3,114th channel is sampled, yielding 17,241 channels and 999,978 pixels. Nonfinite samples are discarded before estimating the median and MAD. If $1.4826\,\mathrm{MAD}$ is nonfinite or nonpositive, the population standard deviation of finite samples is used, and an error is raised if the scale remains invalid. All 21 saved sets of beam statistics use the MAD scale and contain no nonfinite samples. The full intensity transformation does not separately mask nonfinite pixels. The OFF envelope retains the original pixel-wise mean and population-standard-deviation construction.
\endgroup

\begingroup
Injected M01 data directly reuse the median and scale from the same epoch's uninjected M01 data. The six OFF products and their statistics remain unchanged. For each of the raw and normalized representations, score scaling, the HDBSCAN hierarchy, and cluster-retention decisions are fitted to the uninjected science scores and frozen before application to the same epoch's injection candidates. Both representations use the same candidates, injection catalogues, parameters, and recovery rules, without repeating searching or pre-selection. Table~\ref{tab:normalization} therefore compares the two intensity representations under the same frozen science-model evaluation protocol, with no fitting to the injection population.
\endgroup

\begingroup
\subsubsection{Score-construction Sensitivity}\label{sec:3.8.3}
We test sensitivity to score construction by varying the OFF-envelope multiplier and the two score widths one at a time. The search results, band restriction, multibeam pre-selection, injection catalogues, and recovery matcher remain fixed. For each setting and epoch, we recompute scores from the intensity products, fit scaling and HDBSCAN to uninjected science rows, and freeze the fit before assigning injection-run rows. Unlike the May fixed-score test, this recomputes the scores themselves. It requires neither another BLISS search nor new injections.
\endgroup

The nominal configuration is $(k,\sigma_{\rm vote},h_{\rm cont})=(2,15,15\ {\rm Hz})$. We vary $k$ to 1.5, 2.5, or 3.0, or either score width to 7.5 or 22.5 Hz, holding the other parameters fixed. Vote weights remain truncated at three Gaussian standard deviations. Injected profile widths and recovery-matching tolerances are unchanged. The eight configurations across three epochs yield 24 comparisons. These retrospective tests assess sensitivity without using July recovery to select a new configuration.

\begingroup
\subsubsection{Empirical Background Controls}\label{sec:3.8.4}
We compare two score populations using the same epoch's uninjected observations. One comprises science candidates that pass BLISS detection, band restriction, and multibeam pre-selection. The other comprises sampling trajectories defined by randomly selected midpoint frequencies and drift rates. For both populations, we read the existing observed intensities along their respective tracks and calculate scores in the same way. Random sampling determines where the data are read and adds no signal to the observations.

We group the random trajectories by midpoint frequency and drift rate. The 1050--1450 MHz band is divided into eight 50-MHz intervals. Positive and negative drifts are grouped separately, each into three absolute-drift intervals, $(0,1)$, $[1,3)$, and $[3,5)$ Hz s$^{-1}$. A separate zero-drift group gives seven drift groups in total. We independently draw 80 trajectories for each frequency--drift combination, yielding 4,480 per epoch. Nonzero absolute drift rates and midpoint frequencies are drawn continuously and uniformly within their allowed ranges. Each epoch's PCG64 random sequence is determined by seed 20261001 and a hash of the epoch identifier. Sampling is unrestricted by BLISS hit locations or the usable injection subbands and does not avoid interference on the basis of intensity.

Each random trajectory extends from the center of the first time sample to the center of the last. May has 116 samples spanning 1,173.06 s, and each July epoch has 58 samples spanning 581.43 s. The end frequency is the start frequency plus the drift rate multiplied by this span. Midpoint frequencies are drawn subject to both endpoints lying within 1050--1450 MHz and at least 100 Hz from the band edges. The sampled frequencies are not aligned to channel centers.

We compare the two score populations using empirical cumulative distribution functions (ECDFs). A curve's height at a given score is the fraction of values at or below that score. All 4,480 random trajectories in each epoch yield valid scores and receive equal weight, so each of the 56 frequency--drift combinations contributes $1/56$. The science populations contain 109,013, 30,891, and 29,572 candidate rows in the three epochs, respectively, with equal weight per row. Records with identical scores are counted separately, and scores of zero and one are included. The enlarged low-score views retain the full population as the denominator.

Random trajectories can cross real interference, and nearby trajectories can have correlated scores. This comparison therefore characterizes scores obtained by random sampling of the observed background and their differences from, and overlap with, the science-candidate score distributions. It cannot estimate the full-pipeline false-positive rate.
\endgroup

For each score, the enlarged low-score view uses a common upper limit across both populations and all three epochs. We take the largest of the six population-specific 90th percentiles, round upward to a multiple of 0.05, and impose a minimum of 0.05. The resulting limits are 0.10 for the vote score and 0.20 for continuity. Only the displayed axes change, with the full-range view spanning $[0,1]$.
\section{Results}\label{sec:4}
\subsection{Science-candidate Reduction}\label{sec:4.1}
The adopted workflow reduces the full-band M01 hit catalogue from 761,896 to 5,257 rows, a reduction of 99.31\% (Table~\ref{table:4}). Restricting the comparison to the vetted band gives 635,973 to 5,257 rows (99.17\%). After multibeam pre-selection, score calculation, science-derived clustering, and the retention rules together reduce 169,476 rows by 96.90\%. These reductions describe the indicated sequence of operations. None measures the contribution of HDBSCAN alone. The seven-beam total of 5,137,253 describes the search volume and is not the denominator for M01 reduction.

\begin{table*}[!htbp]\centering\caption{Stage-wise Candidate Counts for Uninjected Science Data}\label{table:4}\small\begin{actualtabular}{lrrrrr}\toprule Epoch&\shortstack[r]{Seven-beam\\hits}&\shortstack[r]{M01\\hits}&\shortstack[r]{M01 vetted\\band}&Preselected&Retained\\\midrule
2025-05-09&2,325,131&340,798&267,618&109,013&3,088\\2025-07-10&2,078,695&300,472&263,792&30,891&1,409\\2025-07-18&733,427&120,626&104,563&29,572&760\\Total&5,137,253&761,896&635,973&169,476&5,257\\\bottomrule\end{actualtabular}
\tablecomments{Rows are candidates, not unique physical signals. The seven-beam totals include M01 and its six simultaneous references. The vetted band is 1050--1450 MHz. Pre-selection uses three-channel frequency and one-drift-grid-step matching. This table contains no injections.}\end{table*}

\subsection{Injection Recovery and Loss Accounting}\label{sec:4.2}
The injection run retains 8,122 candidate rows, including native-background candidates and possible injection counterparts (Table~\ref{table:5}). Matching these rows to the injected population recovers 2,815 of 3,000 unique injection IDs (93.83\%). Under the unchanged May-developed rules, the two July epochs recover 1,915 of 2,000 IDs (95.75\%). These fractions apply to the tested signal model, usable subbands, backgrounds, and matching tolerances. Candidate-row counts and recovered-ID counts describe different populations.

\begingroup
Table~\ref{table:6} traces injection recovery through the processing stages and compares the two final retention alternatives. The initial matcher associates 2,849 injection IDs with M01 candidates. The 151 unmatched IDs are grouped by their parameters and checked for nearby candidates below. Multibeam pre-selection removes four further recoveries, and score computation preserves all 2,845 remaining IDs. The adopted hierarchy recovers 2,815 IDs, whereas the parallel point-only rule recovers 2,817. For the nested recovered-ID sets in these data, the 185 unrecovered injections partition as $151+4+0+28+2$, with 28 scored IDs failing the point-only rule and two further losses from the hierarchy. This accounting compares alternative final decisions. Point-only retention is not a processing stage before clustering.
\endgroup

\begin{figure}[H]
\centering
\includegraphics[width=\linewidth]{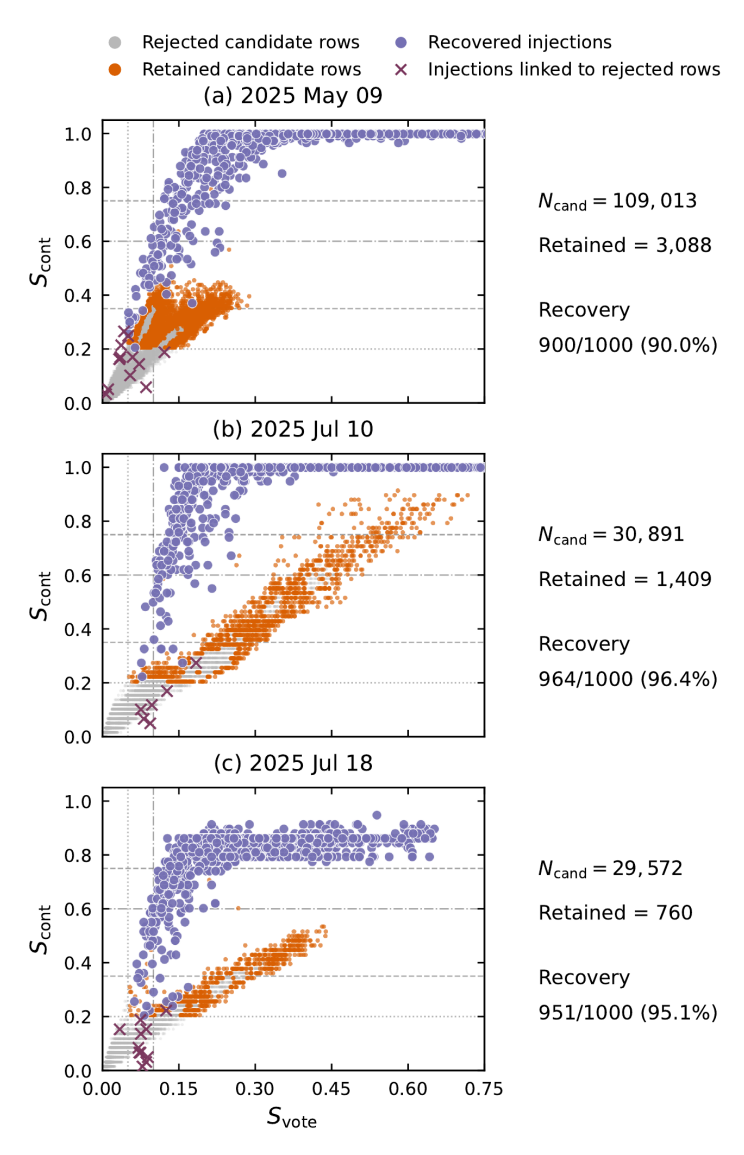}
\caption{Science-derived score spaces and injection recovery. Gray and orange points are excluded and retained uninjected science candidates, respectively. Circles mark recovered rows associated with injections, and crosses mark injections associated with scored rows but not recovered after hierarchy retention, numbering 13, 6, and 11 across the epochs. Injection rows do not participate in fitting. Threshold guides use raw score coordinates. Cluster-level guides apply to cluster medians rather than to every individual point.}\label{fig:4}
\end{figure}

Figure~\ref{fig:4} places injection counterparts in the independently fitted science score spaces. Thirteen May injections, six July 10 injections, and eleven July 18 injections have scored counterparts but are not recovered after hierarchy retention, accounting for the 30 post-scoring losses. The density labels describe score-space structure rather than physical classes of background candidates.

\begingroup
\textbf{Initially unmatched injections.} The three epochs have 85, 30, and 36 injections unmatched in the initial candidate catalogues, totaling 151. Across all epochs, the unmatched fraction in 1200--1300 MHz is 11.65\% (62/532), compared with 5.03\% (151/3,000) overall. Of those 62 cases, 43 are from May. Grouping by drift rate and width gives higher unmatched fractions for the fastest-drifting and narrowest-profile groups, while the nominal amplitude parameter $q$ shows no monotonic trend (Table~\ref{tab:initial-miss-groups}). Each injection contributes to the groupings for several different parameters, so these counts cannot be added together or used to establish a single cause.

\textbf{Nearby-candidate checks.} We examine these 151 injections in a wider window extending $\pm3$ kHz in start frequency, with a drift-rate tolerance equal to the larger of 0.1 Hz s$^{-1}$ and three times the formal recovery drift tolerance. Sixty-six have no saved candidate in this window. The other 85 have nearby candidates, but none satisfies the formal matching conditions. This diagnostic check does not change the recovery fraction.

\begin{table*}[!htbp]\centering\caption{Stage-wise Candidate Counts for the Raw-intensity Injection Run}\label{table:5}\small\begin{actualtabular}{lrrrrr}\toprule Epoch&\shortstack[r]{Seven-beam\\hits}&\shortstack[r]{M01\\hits}&\shortstack[r]{M01 vetted\\band}&Preselected&Retained\\\midrule
2025-05-09&2,325,979&341,646&268,466&109,925&3,999\\2025-07-10&2,079,549&301,326&264,646&31,828&2,396\\2025-07-18&734,309&121,508&105,445&30,536&1,727\\Total&5,139,837&764,480&638,557&172,289&8,122\\\bottomrule\end{actualtabular}
\tablecomments{Seven-beam totals combine the newly searched injected M01 product with the unchanged OFF science hit catalogues. Final retention uses the corresponding uninjected science model. These candidate-row counts are distinct from injection-ID recovery and from results obtained under other evaluation protocols.}\end{table*}

\begin{table*}[!htbp]\centering\caption{Injection-ID Recovery by Processing Stage and Retention Alternative}\label{table:6}\label{tab:injection-recovery}\small\begin{actualtabular}{lrrrr}\toprule Stage or alternative&May 09&July 10&July 18&All epochs\\\midrule
Injected population&1000&1000&1000&3000\\Initial validation-band M01 matches&915&970&964&2849\\After multibeam pre-selection&913&970&962&2845\\After score computation&913&970&962&2845\\Adopted frozen hierarchy&900&964&951&2815\\Point-only comparator&900&965&952&2817\\Adopted recovery (\%)&90.00&96.40&95.10&93.83\\95\% Wilson interval (\%)&87.98--91.71&95.06--97.39&93.58--96.27&92.92--94.64\\\midrule
\multicolumn{5}{l}{\textbf{Exact-zero-drift injections}}\\
Zero-drift injections&104&79&90&273\\
Initial matching&98 (94.23\%)&79 (100.00\%)&89 (98.89\%)&266 (97.44\%)\\
After multibeam pre-selection&96 (92.31\%)&79 (100.00\%)&87 (96.67\%)&262 (95.97\%)\\
After score computation&96 (92.31\%)&79 (100.00\%)&87 (96.67\%)&262 (95.97\%)\\
After frozen-hierarchy retention&92 (88.46\%)&79 (100.00\%)&86 (95.56\%)&257 (94.14\%)\\
\bottomrule\end{actualtabular}
\tablecomments{Counts are unique injection IDs from the same sequential greedy one-to-one matcher. May is the development epoch, and July evaluates unchanged rules, recovering 1,915/2,000 combined (95.75\%, with a descriptive 95\% Wilson interval of 94.77--96.55\%). The hierarchy and point-only rows are parallel alternatives applied to the same scored population. The nested ID sets are a property of these data and need not hold for arbitrary retained candidate sets. Initially unmatched IDs are not confirmed BLISS detection failures. The M01-only injections have $q=100$--150 and occupy predefined usable subbands, so they do not measure near-threshold completeness. Intervals are descriptive because injections share epoch backgrounds. Percentages in parentheses in the zero-drift rows use that epoch's total number of zero-drift injections as the denominator. Using recovery at the preceding stage as the denominator, the combined conditional retention fractions are 262/266 (98.50\%) at pre-selection, 262/262 (100\%) at scoring, and 257/262 (98.09\%) at final retention.}\end{table*}

\begin{table*}[!htbp]\centering\caption{Grouped Statistics for Initially Unmatched Injections}\label{table:7}\label{tab:initial-miss-groups}\small
\makebox[\linewidth][c]{\begin{naturaltabular}{@{}lrr@{}}\toprule Group&\shortstack[r]{Unmatched/\\injected}&\shortstack[r]{Fraction\\(\%)}\\\midrule
\multicolumn{3}{@{}l}{\textbf{Start frequency (MHz)}}\\
1050--1100&14 / 464&3.02\\
1100--1150&14 / 445&3.15\\
1150--1200&23 / 347&6.63\\
1200--1250&36 / 321&11.21\\
1250--1300&26 / 211&12.32\\
1300--1350&16 / 383&4.18\\
1350--1400&14 / 400&3.50\\
1400--1450&8 / 429&1.86\\
\midrule
\multicolumn{3}{@{}l}{\textbf{Injected width (Hz)}}\\
7.45&69 / 992&6.96\\
14.90&41 / 1,017&4.03\\
22.35&41 / 991&4.14\\
\bottomrule\end{naturaltabular}\hspace{2em}%
\begin{naturaltabular}{@{}lrr@{}}\toprule Group&\shortstack[r]{Unmatched/\\injected}&\shortstack[r]{Fraction\\(\%)}\\\midrule
\multicolumn{3}{@{}l}{\textbf{Absolute drift rate (Hz s$^{-1}$)}}\\
$0$&7 / 273&2.56\\
$(0,1)$&22 / 682&3.23\\
$[1,2)$&31 / 655&4.73\\
$[2,3)$&22 / 706&3.12\\
$[3,4]$&69 / 684&10.09\\
\midrule
\multicolumn{3}{@{}l}{\textbf{Nominal amplitude $q$}}\\
100--110&27 / 564&4.79\\
110--120&32 / 672&4.76\\
120--130&28 / 637&4.40\\
130--140&34 / 546&6.23\\
140--150&30 / 581&5.16\\
\bottomrule\end{naturaltabular}%
}
\tablecomments{Counts combine all three epochs. Each fraction uses the total number of injections in its group as the denominator. Frequency and $q$ intervals include the lower endpoint, and the last interval also includes the upper endpoint. Each parameter groups the same population of 3,000 injections.}\end{table*}

A new nearby candidate appears after injection of May ID 190. Its drift-rate offset lies within the formal tolerance, but its start-frequency offset of $-24.89$ Hz exceeds the 22.5-Hz tolerance. The difference dynamic spectrum supports an association between this candidate and the injection. The difference spectrum for May ID 152 also shows the injected increment, but no saved candidate lies in the diagnostic neighborhood defined above. These examples illustrate two possible outcomes among the initially unmatched injections.

\textbf{Exact-zero-drift injections.} Of 273 injected zero-drift signals, 266 are recovered in the initial matching and 257 after final retention. Table~\ref{tab:injection-recovery} gives the stage-wise recovered counts and fractions for each epoch.

Across all 3,000 injections, 151 are initially unmatched, four more are lost in multibeam pre-selection, none is lost during score calculation, and 30 more are lost in score-space filtering. These losses occur at different stages, so all 185 finally unrecovered injections cannot be classified as BLISS misses.
\endgroup

\subsection{Contribution of the Hierarchy}\label{sec:4.3}
The hierarchy retains 5,257 science rows compared with 11,058 under the point-only rule, a reduction of 52.46\% (Table~\ref{tab:hierarchy-ablation}). Injection-run retention falls from 13,882 to 8,122 rows (41.49\%). These row counts measure candidate workload. Actual human inspection time was not measured.

All 2,815 injections recovered by the hierarchy are also recovered by the point-only rule. The latter recovers two additional IDs, injection row 360 on July 10 and row 542 on July 18. The hierarchy has no unique recovery, and neither alternative recovers the remaining 183 IDs. Both additional losses arise from assignment with high membership strength to rejected non-noise clusters, rather than uncertain boundary membership. The 41.49\% reduction in retained injection-run rows therefore costs two additional losses among 3,000 injections. This quantifies a workload--preservation trade-off and does not establish an improvement in detection sensitivity.

\begin{table*}[!htbp]\centering\caption{Frozen-hierarchy Retention Ablation}\label{table:8}\label{tab:hierarchy-ablation}\small\begin{actualtabular}{llrrrr}\toprule Branch&Epoch&\shortstack[r]{Point-only\\rows}&\shortstack[r]{Hierarchy\\rows}&Reduction&\shortstack[r]{Recovered\\point/hierarchy}\\\midrule
Science&May 09&7067&3088&56.30\%&\ldots\\Science&July 10&2595&1409&45.70\%&\ldots\\Science&July 18&1396&760&45.56\%&\ldots\\Injection&May 09&7930&3999&49.57\%&900/900\\Injection&July 10&3588&2396&33.22\%&965/964\\Injection&July 18&2364&1727&26.95\%&952/951\\\bottomrule\end{actualtabular}
\tablecomments{Both alternatives use the same preselected scored population. The hierarchy includes label-dependent cluster and noise-point rules, and injection rows do not define the science model. Recovery counts unique injection IDs, unlike the candidate-row columns. For this population, the hierarchy-recovered ID set is a strict subset of the point-only set. Neither alternative recovers 100, 35, and 48 IDs in May, July 10, and July 18, respectively (183 total). This observed nesting need not hold for arbitrary candidate-row sets.}\end{table*}

\subsection{Fixed-score Sensitivity}\label{sec:4.4}
The May fixed-score test reproduces the adopted baseline of 3,088 science rows, 3,999 injection-run rows, and 900 recovered IDs. Changing the minimum cluster size from 50 to 30 or 70 preserves 900 recoveries, with 3,007 or 3,139 science rows, respectively. Setting \texttt{min\_samples} to 10 or 30 yields 1,603 or 4,604 science rows and 899 or 900 recoveries. The tested local cluster-threshold changes leave the counts unchanged. Across all HDBSCAN and retention-setting tests, recovery ranges from 891 to 903/1000, with 891 at the stricter intermediate point-vote threshold of 0.07. Retention therefore depends on these choices, and recovery shows a smaller dependence. This test holds the scores fixed and does not vary $k$, the Gaussian width, or the continuity corridor.

Varying drift tolerances also changes candidate associations. Using one grid step, 0.01 Hz s$^{-1}$, and 0.05 Hz s$^{-1}$ in multibeam pre-selection yields 109,013/109,013/89,133 rows in May, 30,891/32,927/29,633 on July 10, and 29,572/33,700/28,235 on July 18. The adopted setting is one grid step. In the separate recovery matcher, fixed drift tolerances of 0.01, 0.05, and 0.10 Hz s$^{-1}$ recover 2,377, 2,818, and 2,823 IDs, respectively, compared with 2,815 at the adopted three-step tolerance. These differences reflect the matching definition rather than new measurements of detection efficiency.

\begingroup
\subsection{Global Per-beam Normalization}\label{sec:4.5}
Under the same frozen-model protocol as the primary validation, global per-beam normalization increases retained science candidates from 5,257 to 26,067 rows, a factor of 4.96, and retained injection-run candidates from 8,122 to 28,884 rows, a factor of 3.56 (Table~\ref{tab:normalization}). Recovery changes from 2,815/3,000 (93.83\%) to 2,822/3,000 (94.07\%), a net gain of seven injections or 0.23 percentage points. Comparing individual IDs reveals 15 gained recoveries and eight lost baseline recoveries. The change therefore includes both gains and losses.
\endgroup

\begingroup
Recovery in the three epochs changes from 900, 964, and 951 to 908, 964, and 950. All intensity statistics and score-space models are derived exclusively from the same epoch's uninjected science data and frozen for the injection branch. The raw representation reproduces the primary retained-row and recovery counts. In these data, this global normalization trades a substantial increase in candidate workload for a small net change in recovery, with no uniform benefit across epochs. The comparison does not rule out the value of other beam-calibration approaches.
\endgroup

\begingroup

\begin{table*}[!htbp]\centering\caption{Global Per-beam Normalization of Science and Injection Populations}\label{table:9}\label{tab:normalization}\footnotesize
\begin{actualtabular}{lrrrrrrr}\toprule Epoch&Input&\shortstack[r]{Raw\\point}&\shortstack[r]{Raw\\hier.}&\shortstack[r]{Norm.\\point}&\shortstack[r]{Norm.\\hier.}&\shortstack[r]{Raw\\recovery}&\shortstack[r]{Norm.\\recovery}\\\midrule
\multicolumn{8}{c}{A. Science population, independently fitted for each representation}\\
May 09&109,013&7,067&3,088&13,001&8,563&\ldots&\ldots\\
July 10&30,891&2,595&1,409&17,085&5,176&\ldots&\ldots\\
July 18&29,572&1,396&760&22,204&12,328&\ldots&\ldots\\
Total&169,476&11,058&5,257&52,290&26,067&\ldots&\ldots\\\midrule
\multicolumn{8}{c}{B. Injection population, using the frozen science model for each representation}\\
May 09&109,925&7,930&3,999&13,866&9,441&900/1000&908/1000\\
July 10&31,828&3,588&2,396&17,973&6,130&964/1000&964/1000\\
July 18&30,536&2,364&1,727&23,129&13,313&951/1000&950/1000\\
Total&172,289&13,882&8,122&54,968&28,884&2815/3000&2822/3000\\\bottomrule\end{actualtabular}
\tablecomments{Input, point, and hierarchy columns count candidate rows, while recovery columns give recovered/injected IDs. No search or pre-selection is rerun. In panel A, each representation is independently scaled and clustered on uninjected science candidates. In panel B, the models from panel A are held fixed and applied to injection candidates, which also reuse the uninjected science M01 intensity statistics. Recovery columns refer to the hierarchy alternative. The raw representation matches the primary validation in Tables~\ref{table:5} and \ref{table:6}.}\end{table*}
\endgroup

\begingroup
\subsection{Score-parameter Sensitivity and Empirical Background}\label{sec:4.6}
Varying one score-construction parameter at a time tests the dependence on the OFF-envelope multiplier and track-score widths (Table~\ref{tab:score-sensitivity}). The baseline $(k,\sigma_{\rm vote},h_{\rm cont})=(2,15,15\ {\rm Hz})$ reproduces 5,257 retained science rows, 8,122 retained injection-run rows, and 2,815 recovered IDs. All configurations use the existing BLISS hits, multibeam pre-selection, and 3,000 original M01-only injections in usable subbands. Scores are recomputed from intensity data. Upstream searches are not rerun, and no new full-band signals are injected.
\endgroup

The fixed-width baseline also reproduces the archived science and injection-run scores within the numerical comparison tolerance and recovers the same retained-row and recovered-ID sets. Candidate records agree on their common fields. These checks support the adopted configuration, although they do not reconstruct every historical command or default. An optional adaptive-width branch exists in the code, but its presence alone does not establish that it was used. Section~\ref{sec:5.4} discusses the remaining input-provenance limitations.

\begin{figure*}[!htbp]
\centering
\includegraphics[width=\linewidth]{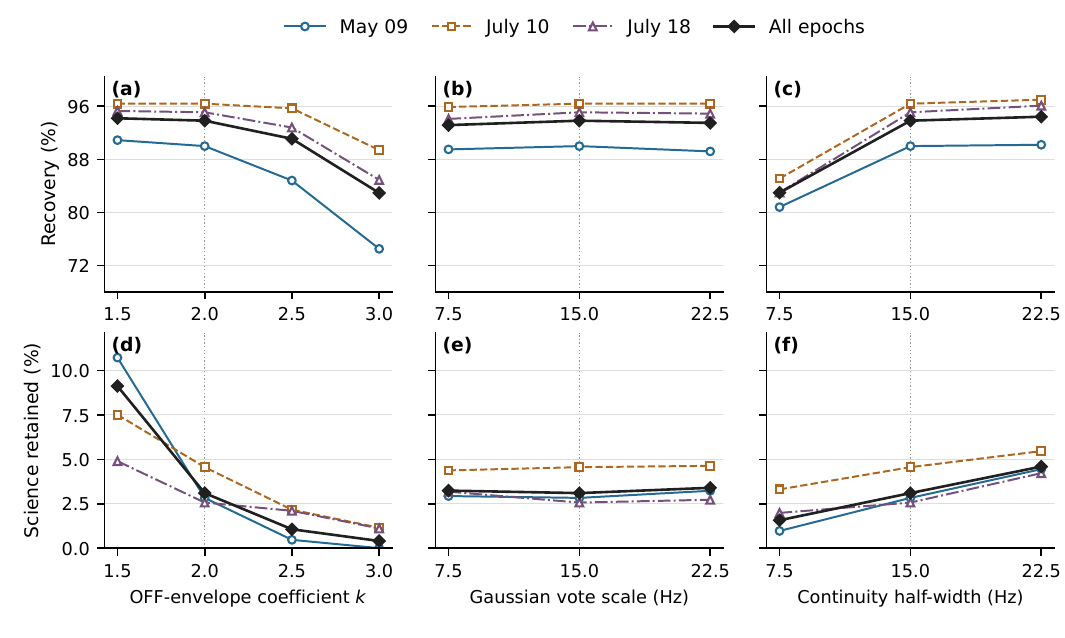}
\caption{Sensitivity to the OFF-envelope multiplier, Gaussian vote scale, and continuity half-width (columns). Vertical dotted lines mark the nominal settings $(2,15,15\ {\rm Hz})$, with the other two parameters remaining nominal in each column. Each configuration uses the same search and pre-selection populations, with scores recomputed and the science-derived model refitted before freezing it for injection evaluation. Top panels show recovered injection IDs divided by 1,000 per epoch or 3,000 combined. The tested population is M01-only with $q=100$--150 in usable subbands. Bottom panels show retained science rows divided by 109,013, 30,891, and 29,572, respectively, or 169,476 combined. Science retention measures candidate workload, not a false-positive rate.}\label{fig:5}
\end{figure*}

The parameter dependence is substantial (Figure~\ref{fig:5}). Increasing $k$ to 3.0 reduces the science list to 692 rows but loses 327 baseline recoveries and gains none. Reducing $k$ to 1.5 increases it to 15,460 rows, gaining 15 IDs and losing four. A 7.5-Hz continuity corridor loses 326 baseline recoveries, whereas a 22.5-Hz corridor yields 7,788 science rows and a net gain of 18 recovered IDs. These retrospective comparisons quantify the workload--recovery trade-off. They neither optimize the configuration nor imply that July outcomes were used to select the baseline.

\begin{figure*}[!htbp]
\centering
\includegraphics[width=\linewidth]{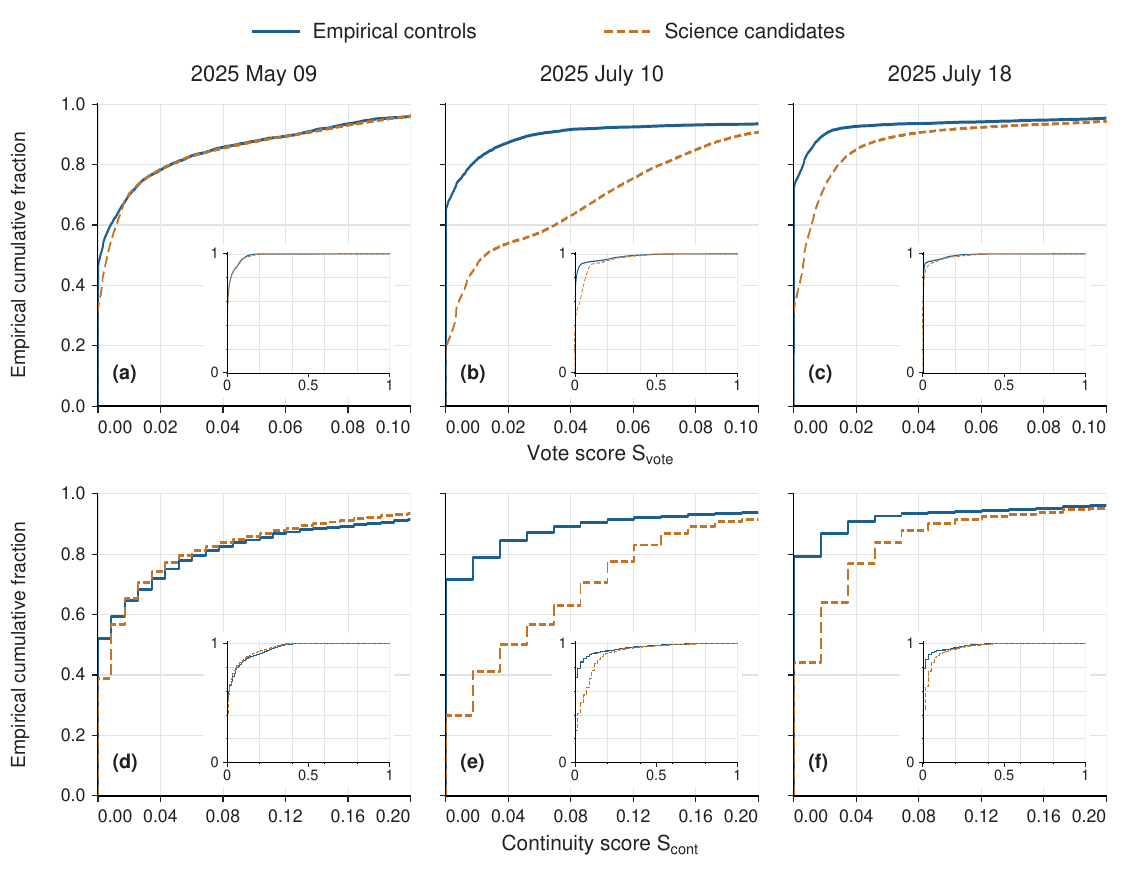}
\caption{Empirical score distributions for control trajectories and preselected science candidates. Main panels show the low-score region of the vote (top row, 0--0.10) and continuity (bottom row, 0--0.20) distributions, with insets showing the full $[0,1]$ score range. Columns correspond to the three epochs. Blue solid and orange dashed curves represent controls and science candidates, respectively. Each view uses the same populations of 4,480 controls across 1050--1450 MHz and 109,013, 30,891, and 29,572 science rows in May, July 10, and July 18, respectively. Every curve uses all finite valid scores in its population as the denominator, including exact zeros. Enlarging the low-score region neither removes values nor renormalizes the ECDF. Controls include real RFI and bypass detection and pre-selection, so their selection differs from that of science candidates. Neither population calibrates a full-pipeline false-positive rate.}\label{fig:6}
\end{figure*}

The empirical background comparison scores 4,480 control trajectories per epoch using the sampling design in Section~\ref{sec:3.8.4}. Figure~\ref{fig:6} compares their ECDFs with those of preselected science hits, showing both the full range and the low-score region. Controls sample real RFI-contaminated backgrounds without trigger selection, whereas science hits have passed detection and pre-selection. This difference in selection governs the interpretation. Neither sample is a ground-truth negative set or a calibration of the full-pipeline false-positive rate.

\begin{table*}[!htbp]\centering\caption{Sensitivity to the OFF-envelope Multiplier and Track-score Widths}\label{table:10}\label{tab:score-sensitivity}\small\begin{actualtabular}{lrrrrrr}\toprule Setting&\shortstack[r]{Science\\rows}&\shortstack[r]{Injected-data\\rows}&\shortstack[r]{Recovered\\IDs}&\shortstack[r]{Recovery\\(\%)}&\shortstack[r]{Gained\\IDs}&\shortstack[r]{Lost\\IDs}\\\midrule
Baseline $(2,15,15)$&5,257&8,122&2,815&93.83&0&0\\
$k=1.5$&15,460&18,358&2,826&94.20&15&4\\$k=2.5$&1,809&4,578&2,733&91.10&0&82\\$k=3.0$&692&3,204&2,488&82.93&0&327\\
$\sigma_{\rm vote}=7.5$ Hz&5,495&8,346&2,795&93.17&1&21\\$\sigma_{\rm vote}=22.5$ Hz&5,764&8,609&2,805&93.50&0&10\\
$h_{\rm cont}=7.5$ Hz&2,672&5,173&2,489&82.97&0&326\\$h_{\rm cont}=22.5$ Hz&7,788&10,682&2,833&94.43&21&3\\\bottomrule\end{actualtabular}
\tablecomments{Widths not explicitly changed remain 15 Hz, and $k$ is dimensionless. Each setting is recomputed from intensity data and independently fitted on uninjected science rows for each epoch, then frozen for injected-data assignment. Gained/lost IDs are relative to baseline and need not equal a simple monotone subset. Recovery is out of all 3,000 original injections. No upstream search or pre-selection was rerun.}\end{table*}

\subsection{Candidate Assessment and Independent Search}\label{sec:4.7}
The same author assessed all 5,257 retained science tracks, including those assigned to additional windows, and found no credible target-centered candidate in the searched narrowband linear-drift class. The separate start-frequency association links 4,666 rows to legacy review windows and assigns 591 to the additional queue, comprising 217, 291, and 83 for the observations on 2025 May 09, July 10, and July 18, respectively. These counts describe window organization, not full-track containment or individual inspection decisions. A complete per-row rejection inventory and an inter-reviewer agreement measure are unavailable.

\begin{figure*}[!htbp]
\centering
\includegraphics[width=\linewidth]{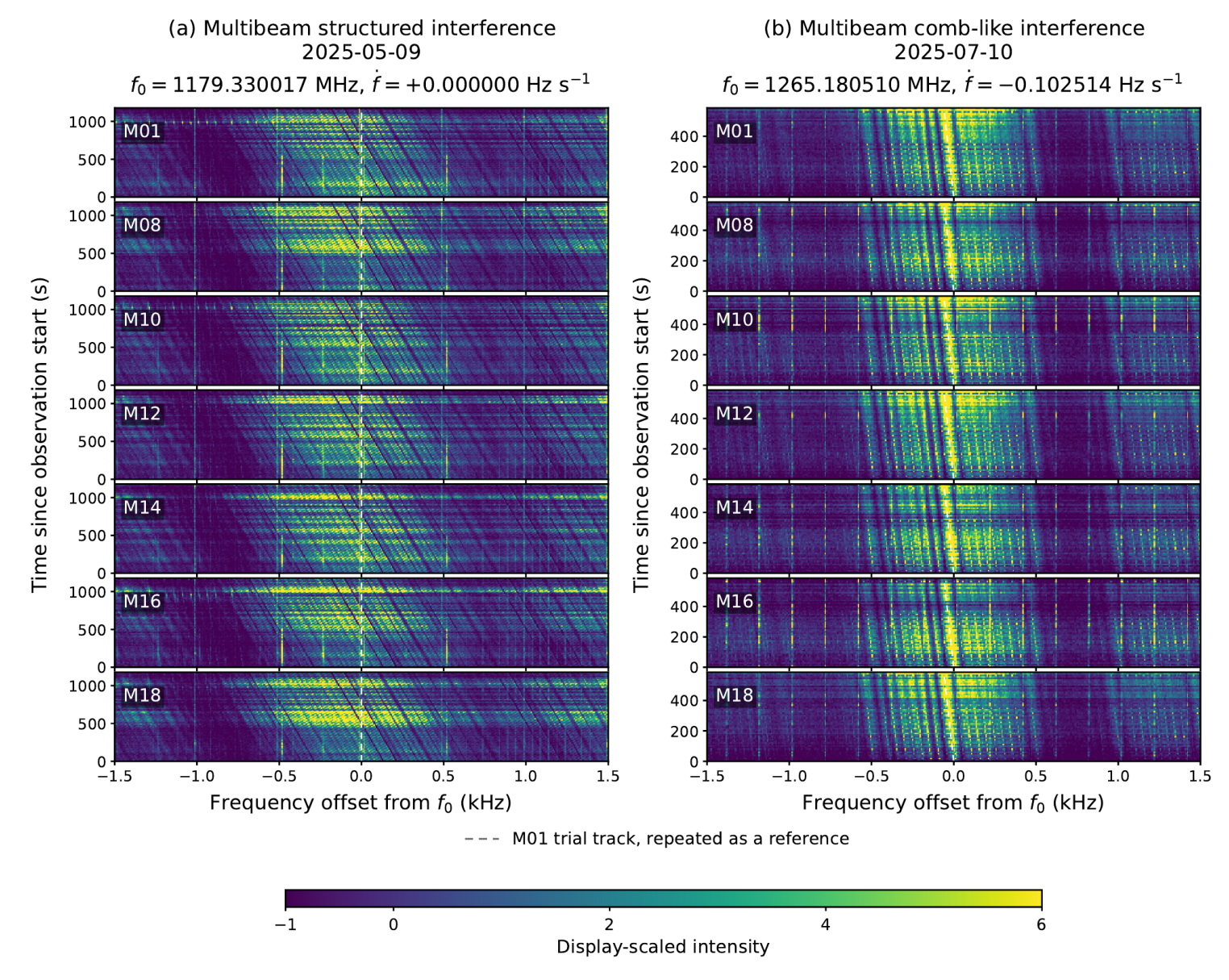}
\caption{Two retained-list examples excluded after seven-beam inspection, showing structured multibeam interference around 1179.330017 MHz on May 09 and comb-like multibeam structure around 1265.180510 MHz on July 10. The M01 trial track is repeated in each OFF panel as a positional guide. Beam-wise robust display scaling and clipping reveal morphology but do not express calibrated relative beam intensities. The interpretation relies on combined spectral and spatial context. Near-zero drift by itself is not a veto.}\label{fig:7}
\end{figure*}

The examples at 1179.330017 MHz on May 09 and 1265.180510 MHz on July 10 show shared multibeam structure and comb-like context (Figure~\ref{fig:7}). Corresponding frequency--time structures appear in M01 and all six simultaneous OFF beams, failing the adopted M01-localization criterion. This spatial correspondence provides the decisive exclusion evidence, while zero or low drift alone does not. The examples illustrate the assessment without identifying a unique instrumental mechanism for every rejected row.

For the observations on 2025 May 09, July 10, and July 18, respectively, the independent turboSETI search produces 86,722, 110,423, and 151,628 raw hits over 19 beams (348,773 total) and 118, 169, and 112 seven-beam event candidates (399 total). The corresponding earlier event counts of 119, 170, and 113 included one header row from each CSV, which is excluded from the counts here. Inspection also finds no credible candidate. The searches therefore agree on the final observational result, but their different beam scopes, hit definitions, and event construction preclude a direct performance comparison from these totals.

\subsection{Nominal Radiometer-equation Sensitivity}\label{sec:4.8}
For comparison with narrowband-search conventions (\citealt{enriquez17}; \citealt{tao23_barnard_fast}), the nominal equivalent isotropic radiated power (EIRP) threshold is
\begin{equation}{\rm EIRP}_{\min}=4\pi d^2F_{\min},\label{eq:20}\end{equation}
\begin{equation}F_{\min}=\sigma_{\min}\frac{2k_B}{A_{\rm eff}/T_{\rm sys}}\sqrt{\frac{\Delta\nu}{n_{\rm pol}t_{\rm obs}}}.\label{eq:21}\end{equation}
We adopt $d=38.03$ pc, $\sigma_{\min}=10$, $\Delta\nu=7.45$ Hz, $n_{\rm pol}=2$, $A_{\rm eff}/T_{\rm sys}=2000$ m$^2$ K$^{-1}$, and $t_{\rm obs}=N_t t_{\rm samp}$. The resulting nominal thresholds are $1.34\times10^{11}$ W for May and $1.90\times10^{11}$ W for either July epoch, with no coherent combination of epochs. These single-epoch radiometer estimates omit some losses from drift, morphology, filtering, duty cycle, and multibeam response. They are neither empirical completeness limits nor equivalents of the injection-recovery fractions.

\section{Discussion}\label{sec:5}
Track-level intensity comparisons complement multibeam hit coincidence. A missing OFF hit does not establish an absence of OFF intensity near the M01 track, since the dynamic spectra can reveal structure that the hit catalogues omit. Vote and continuity summarize the concentration of excess above the simultaneous OFF reference near the trial track and its persistence across time samples. These scores make the retention criteria explicit while leaving physical interpretation to the subsequent assessment.

\subsection{Candidate Workload and the Role of the Hierarchy}\label{sec:5.1}
The hierarchy reduces retained science rows by 52.46\% and injection-run rows by 41.49\% relative to the point-only rule, at the cost of two additional injection losses. Every hierarchy-recovered ID belongs to the point-only recovered set in this experiment. The principal benefit is therefore a smaller inspection list with little additional loss in the tested population. This nesting need not hold for arbitrary candidate-row sets. A retained cluster can include members that fail the point rule, and a rejected cluster can include members that pass it.

\begingroup
Both additional losses occur in rejected non-noise clusters, illustrating the cost of a collective retention decision. The 183 IDs recovered by neither alternative cannot be attributed to that hierarchy-specific choice. Most losses occur earlier, with 151 IDs unmatched at the initial accounting stage, four lost during pre-selection, and 30 lost between scoring and final hierarchy retention. Because the initially unmatched group has not been exhaustively diagnosed, it cannot be interpreted as a measured BLISS miss rate.
\endgroup

\begingroup
\subsection{Scope of the Signal-preservation Result}\label{sec:5.2}
The 93.83\% recovery applies to M01-only injections with the specified widths, drift proposals, $q=100$--150, usable subbands, and matching tolerances. It establishes preservation for this controlled population, rather than completeness near S/N$=10$ or for all narrowband morphologies. Rapid or nonlinear drift and celestial signals with detectable sidelobe leakage into OFF beams remain untested. In addition, the injections place Gaussian profiles only at the time-sample positions and omit intra-integration Doppler smearing. At the maximum injected drift of 4 Hz s$^{-1}$, a physical signal moves by approximately 40.80 Hz during 10.2005 s, exceeding the injected widths of 7.45--22.35 Hz. The experiment therefore does not fully reproduce the recorded morphology of physically drifting signals across the tested drift range or calibrate the associated detection and filtering losses. The injections also share epoch backgrounds and do not constitute 3,000 independent samples of the full RFI environment. The July results support reuse of fixed rules in two later observations. Broader validation would require additional observing modes and calibrated multibeam responses.
\endgroup

\begingroup
\subsection{Instrumental and Parameter Dependence}\label{sec:5.3}
Gain and bandpass differences can alter the excess map without changing sky localization. Published FAST beam and polarization measurements motivate attention to this instrumental dependence (\citealt{jiang20}; \citealt{chen25_fast_stokes}; \citealt{ching25_fast_polarization}). In the frozen science-model comparison, global per-beam normalization gains a net seven recovered IDs while substantially increasing the retained candidate load (Section~\ref{sec:4.5}). This tests only one representation and cannot replace beam calibration or rule out improvements from frequency-dependent calibration. The scores describe comparisons in the stated backend representation, not calibrated ON/OFF flux ratios.
\endgroup

The two sensitivity tests address different choices. The May test varies clustering and retention settings at fixed scores, whereas the intensity-level test varies the OFF-envelope multiplier or a track-score width before refitting. The latter reveals a substantial workload--recovery trade-off (Table~\ref{tab:score-sensitivity}). Setting $k=1.5$ gains a net 11 recovered IDs, or 0.37 percentage points, while increasing the science list by a factor of 2.94, from 5,257 to 15,460 rows. Widening $h_{\rm cont}$ to 22.5 Hz gains a net 18 IDs, or 0.60 percentage points, while increasing science rows by 48.15\% to 7,788. Conversely, $k=3.0$ reduces the list to 692 science rows and recovery to 2,488 IDs, while a 7.5-Hz continuity corridor yields 2,489 recoveries. These retrospective tests hold upstream candidates and the original injection population fixed. They quantify parameter dependence without establishing a global optimum or justifying a new configuration selected from July outcomes. The full-band controls place the score distributions in context, but provide neither ground-truth negative labels nor a full-pipeline false-positive rate.

\subsection{Assessment, Provenance, and Reuse}\label{sec:5.4}
Human assessment remains part of the nondetection result. The authors confirm inspection of the full retained list, although detailed per-candidate rationales and inter-reviewer repeatability are undocumented. Representative spectra illustrate the decisions, and start-frequency associations organize review windows. Together they do not constitute a fully reproducible expert-label catalogue. Agreement with turboSETI provides an independent check on the final observational conclusion, rather than a matched-candidate benchmark or a substitute for injection validation. Three short observations cannot exclude intermittent or otherwise untested emission from K2-18.

Implementation checks reproduce the adopted scores and candidate accounting, with several limits to historical provenance. The recovered generator and inspected library support the amplitude-conversion description, but the realized amplitudes, background estimates, and fallback choices were not logged for individual injections. The exact historical invocation and library version also remain unverified. Saved OFF-envelope attributes and the baseline comparison support the adopted score configuration without reconstructing every software default. Input checks use recorded HDF5 paths, sizes, and modification times rather than independent whole-file hashes, limiting verification of exact input identity. These uncertainties accompany the measured recovery of the original population. The checks do not extend validation to newly generated full-band or realistic multibeam signals.

The reusable elements are the simultaneous intensity reference, explicit track scores, separation of science fitting from injection evaluation, and separate accounting of candidates and injected signals. Applying them to another beam selection, backend representation, or observing mode requires checking the corresponding assumptions and validating the relevant signal population.

\section{Conclusions}\label{sec:6}
We present a multibeam track-score framework for candidate vetting and apply it to three FAST observations of the unresolved K2-18 system. After band restriction and multibeam hit matching, an empirical six-beam intensity envelope defines the M01 excess along each surviving track. Vote and continuity scores then provide the features for density clustering and fixed, label-dependent retention.

The complete M01 workflow, including band-edge trimming, reduces 761,896 initial rows to 5,257 candidates (99.31\%). Seven-beam inspection finds no credible signal in the searched narrowband, approximately linear-drift class. An independent turboSETI search reaches the same observational conclusion, although differences between the searches preclude an inference of equal performance.

Evaluation with science-derived frozen models recovers 2,815 of 3,000 M01-only injections (93.83\%), including 1,915 of 2,000 in July (95.75\%) under unchanged rules. The hierarchy retains 8,122 injection-run candidate rows, compared with 13,882 for the point-only rule, and loses two additional injected signals while gaining none uniquely. This reduction in candidate load has a small additional recovery cost for the tested population with $q=100$--150 in usable subbands. It does not measure near-threshold completeness.

Varying the OFF-envelope multiplier and track-score widths yields 692--15,460 retained science rows and 2,488--2,833 recovered injection IDs, demonstrating substantial parameter dependence. Full-band uninjected controls provide context for the score distributions, rather than a full-pipeline false-positive rate. These tests retain the original search and pre-selection populations. Newly injected full-band signals, intra-integration Doppler smearing, multibeam sidelobe leakage, and near-threshold signals remain outside the validation scope. Within these limits, the framework reduces the candidate list through explicit track-based comparisons and evaluates signal preservation separately from science-model fitting.

\newpage
\section*{Acknowledgments}
We sincerely appreciate the insightful and useful comments of the referee, which helped us improve our manuscript. This research was supported by the National SKA Program of China under Grant No.\ 2025SKA0120104, Shandong Provincial Natural Science Foundation (ZR2024QA180), Scientific Research Fund of Dezhou University 4022504019 and 4022504027, National Key R\&D Program of China, No.\ 2024YFA1611804, the China Manned Space Program with grant No.\ CMS-CSST-2025-A01, Dezhou University Discipline (Platform) Construction Project ``Intelligent Processing and Analysis of Radio Data'' (023XKZX017), Dezhou University School-level Project ``Research on Single-pulse Signal Search Methods Based on Deep Learning'' (2022xjrc211), Dezhou Municipal Project ``Research on Fast Radio Burst Search Methods Based on Deep Learning'' (2022dzkj097), Industry-collaboration Project ``Intelligent Processing and Analysis of Radio Data'' (HXKT2023021), the National Natural Science Foundation of China (Grant No.\ 12573033), and the Shandong Provincial Natural Science Foundation of China (Grant No.\ ZR2025MS81). Data processing was carried out using servers at the FAST Data Center in Dezhou University. We thank the FAST operations and engineering teams for making these observations possible.

\begingroup
\Needspace{11\baselineskip}
\section*{Code and Data Availability}
\hypersetup{hidelinks}
The code for track scoring, clustering, frozen-model prediction, and injection-recovery matching is publicly available on GitHub (\url{https://github.com/llyzzzz/FAST-K2-18-track-score-filtering}). The injection catalogues and derived candidate tables are available from the corresponding authors on request. The original backend FITS data may be requested from the FAST Observatory. The HDF5 intensity products used in this work were converted from those FITS data and are available from the corresponding authors on request.
\endgroup

\end{document}